\documentclass[letterpaper,11pt,leqno]{article}
\usepackage{paper, math}
\usepackage{flafter,placeins}

\hypersetup{pdftitle={Workplace Injury Risk and the Gender Wage Gap}}

\defcitealias{abowd1999high}{AKM}
\begin{document}

\title{Workplace Injury Risk and the Gender Wage Gap}

\author{Francesco Del Prato, Salvatore Lattanzio
\thanks{We thank Francesca Carta, Federico Cingano, Marta De Philippis, Matteo Paradisi, Anna Raute, Nina Roussille and Rune Vejlin for helpful comments.
Francesco Del Prato: \emph{Department of Economics and Business Economics, Aarhus University}, \href{mailto:francesco.delprato@econ.au.dk}{francesco.delprato@econ.au.dk}.
Salvatore Lattanzio: \emph{Bank of Italy}, \emph{RFBerlin}, and \emph{Dondena},
\href{mailto:salvatore.lattanzio@bancaditalia.it}{salvatore.lattanzio@bancaditalia.it}.
The views expressed in this paper are those of the authors only and should not be attributed to the Bank of Italy nor to the Eurosystem.
}}

\date{December 2026}

\begin{titlepage}
\maketitle

Men suffer workplace injuries far more often than women.
Is part of the gender wage gap compensation for this risk?
Using Italian worker, firm, and injury data, we estimate two-way fixed effects models of pay and injuries across firms and broad occupations and decompose employer--occupation pay into pay--schedule and allocation components.
Riskier jobs pay more, similarly for men and women, and workplace safety explains 5 percent of the employer--occupation pay gap or 2 percent of the overall gender wage gap, almost entirely through allocation.

\vspace{1cm}
{\footnotesize{\color{gray}\textsc{Keywords}}:
Gender wage gap,
workplace injuries,
compensating differentials,
AKM,
rent sharing.
}

{\footnotesize{\color{gray}\textsc{JEL Classification}}:
J16, J28, J31, J64, J71.
}

\end{titlepage}

\section{Introduction}\label{s:introduction}

Men suffer workplace injuries far more often than women.
In the Italian private sector, 2.5 percent of men and 1.5 percent of women experience a workplace accident each year that keeps them off work for at least a week.
Men's rate is about 70 percent higher overall, with wider gaps in construction and manufacturing.
Physical danger is the canonical job attribute predicted to command a compensating wage differential \citep{rosen1986theory}.
This paper asks how much of the gender wage gap reflects men sorting into riskier workplaces or earning a larger wage premium for workplace risk.

We find that workplace safety explains a meaningful share of the gender pay gap.
Using Italian matched employer--employee records, firm balance sheets, and individual injury claims for 2005--2019 (13.5 million workers and 119 million person-years), we show that non-fatal injury risk accounts for 5 percent of the gender gap in employer--occupation pay, or 1.6 percent of the overall weekly wage gap.
Riskier jobs pay a similar percentage premium to men and women, so almost the entire contribution comes from men holding riskier jobs.
Across firms and broad occupations employing both genders, men's jobs carry an annual injury risk 0.31 percentage points higher than women's.
That gap is narrower than the 1 percentage point raw workforce gap both because single-gender and smaller workplaces fall outside our dual-gender sample and because a large share of the remaining injury gap arises across finer tasks and workers inside the same firm and broad occupation.

Measuring compensation for risk requires separating job attributes from worker composition.
In cross-sectional data, wages and injury rates correlate negatively because higher-earning workers cluster in safe office jobs while lower-earning workers hold riskier manual jobs.
We therefore ask whether employers and broad occupations with worse safety records pay more to the same worker.
Italy offers two institutional advantages for this comparison.
First, Italian Social Security (INPS) logs every workplace injury lasting at least seven consecutive days and links it directly to the employer where the accident occurred.\footnote{%
The dataset comes from INPS archives held at the Bank of Italy and follows the complete workforce of a representative sample of private-sector firms across their careers, including job spells at employers outside the sample.}
Second, Italian wage floors are set by national collective bargaining agreements (\emph{contratti collettivi nazionali di lavoro}, or CCNLs) that cut across industry lines: a single contract, such as metalworking, covers employers across several two-digit industries, while a single industry uses multiple agreements \citep{del2024heterogeneous}.
Comparing employers under the same collective agreement holds bargaining institutions and contractual pay floors fixed while retaining three quarters of cross-industry dispersion in injury risk.

Estimating how wages vary with workplace risk does not by itself show whether risky jobs fully compensate workers for danger, why men and women sort into different workplaces, or how job sorting maps into a pay decomposition.
We therefore develop a model of Nash wage bargaining and job choice to guide both the empirical specification and its welfare interpretation.
In the model, a riskier job raises pay through two channels that wage data cannot separate: lower employer safety spending, which expands match surplus, and partial compensation for expected injury harm.
Because this premium need not cover full injury disutility, a risky job can pay more yet still attract fewer workers, and the same percentage wage premium for risk translates into fewer euros per year when baseline earnings are lower.
Under proportional worker efficiency, log wages split additively into a worker component and a job component that absorbs both productivity and injury risk.
This delivers a more granular version of the two-way fixed effects model of \citet[][AKM]{abowd1999high}.
Aggregating jobs to observed employer--occupation cells employing both genders yields a Kitagawa--Oaxaca--Blinder decomposition of the employer--occupation pay gap into a pay-schedule part (different pay in the same cell) and an allocation part (men and women working across different ones).

We take this framework to the data at the level of employer--occupation cells: blue-collar jobs (including apprentices) and white-collar jobs (including managers and executives) within each firm.
We estimate gender-specific AKM wage models to measure employer--occupation pay and an AKM injury model pooled across men and women to isolate each cell's persistent injury risk net of individual injury propensity.\footnote{%
Following \cite{PalladinoBabetGodechotAKM}, we construct whole-worker and within-worker sample splits to correct limited-mobility bias in the AKM variance decompositions. We also validate the injury AKM specification with mover event studies and checks of additivity following \cite{card2013workplace}.}
Unlike wages, workplace injuries show zero sorting of more injury-prone workers into riskier cells once limited-mobility bias is removed, while finite-sample estimation error accounts for 44 percent of the raw variance in estimated injury effects.
To measure how pay responds to employer productivity and safety without attenuation from this noise, we regress male and female cell wage effects on log value added per worker and estimated injury risk, holding occupation and collective agreement fixed.
We instrument injury risk with its counterpart from the opposite whole-worker sample split via 2SLS.
Using the estimated coefficients in the Kitagawa--Oaxaca--Blinder decomposition splits both the pay-schedule and allocation parts into the contributions of collective agreements, occupations, productivity, and injury risk.

The decomposition shows that the gender gap in employer--occupation pay is mostly about where men and women work.
Across shared employer--occupation cells, this pay gap is 7.8 log points, roughly one third of the 23.8 log-point weekly wage gap in this sample.
Nearly two thirds of this gap (64.4 percent, or 5.0 log points) reflects allocation across different cells, while 35.6 percent (2.8 log points) reflects different pay inside the same firm and occupation, roughly half of which comes from women capturing smaller productivity rents.\footnote{%
Following \cite{CardCardosoKline2016}, we normalize male and female cell effects to have zero mean in hospitality. The 5.0 log-point allocation gap and the injury contribution in log points do not depend on this choice, whereas the pay-schedule gap and all percentage shares do.}
Most of this allocation gap arises across collective agreements: men work far more often under higher-paying contracts, which alone account for 61.8 percent of the employer--occupation pay gap.\footnote{%
Because pay pass-through coefficients are identified from variation within a contract, the data identify this 61.8 percent total cleanly without separating institutional pay floors, productivity, and risk across contracts.}
Occupational sorting works in the opposite direction, narrowing the gap by 15 percent because women work in higher-paying white-collar jobs more often than men \citep{Goldin2014}.

One way workplace risk could widen the gender wage gap is if employers paid women less than men for facing the same injury probability.
Our regressions find no evidence of that channel.
Even with universal public injury insurance (INAIL) and national collective agreements, employers pay a clear risk premium above contractual floors.
Under 2SLS with collective-agreement fixed effects, a one percentage point higher annual injury probability raises pay by 1.16 percent for men and 1.09 percent for women, or roughly one year of earnings per expected injury (about 360 and 220 euros per year per percentage point at sample average earnings).
A premium near 1 percent persists even between two employers in the same two-digit industry and collective agreement.
Women receive 94 percent of men's risk slope, statistically indistinguishable from parity.
Lower baseline earnings account for 84 to 90 percent of women's smaller euro premium; applying men's slope to women's earnings would add just 15 euros per year.
Employer productivity looks very different: inside the same cells, women capture 87 percent of men's wage response to value added per worker, a statistically significant gap.
Our model explains why the two slopes diverge: productivity pass-through scales directly with worker bargaining power, whereas risk pay puts weight on direct injury compensation and rises in percentage terms when baseline earnings are lower.

In the decomposition, unequal pricing of risk inside the same cell accounts for less than 1 percent of the employer--occupation pay gap (0.6 to 0.7 percent).
Out of the total injury contribution of 3.7 percent under OLS and 5.0 percent under 2SLS (roughly 60 to 80 euros per year for a woman at sample average earnings), nearly all of it comes from sorting into riskier workplaces, split between men working under riskier collective agreements (1.7 to 2.3 percent) and at riskier employers and occupations within the same contract and industry (1.2 to 1.7 percent).
Finally, replacing collective-agreement fixed effects with two-digit industry fixed effects yields the same 3.7 to 5.0 percent injury share and leaves all main conclusions unchanged, as does measuring productivity with net sales per worker.

\paragraph{Contribution to the literature}
This paper connects two strands of the literature.
First, we bring a directly measured workplace disamenity into the literature on firms, sorting, and the gender wage gap.\footnote{%
For recent reviews, see \cite{BlauKahn2017}, \cite{OlivettiPanPetrongolo2024}, and \cite{CasaricoLattanzio2025}.
Gender sorting is likewise the dominant driver of early-career pay gaps across college majors, where \cite{HumphriesJoensenVeramendi2024} find that field-of-study sorting accounts for roughly 60 percent of the gap among Swedish graduates while returns to skills are similar by gender.}
Following \cite{CardCardosoKline2016}, studies across many countries decompose gender differences in AKM firm premiums into sorting across employers and pay-setting within employers and find that firm premiums account for roughly 10 to 30 percent of the gender wage gap \citep{Bruns2019,casarico2024firms,boza2024flexible,PalladinoRouletStabile2025,PalladinoEtAl2025}.
Revealed-preference and structural studies show that unobserved composite firm amenities explain a large share of firm pay dispersion and sorting \citep{Sorkin2018,TaberVejlin2020,LamadonMogstadSetzler2022}.
Evidence on specific non-wage attributes also points to sizable gender effects: \cite{morchio2024gender} attribute half of the Brazilian gender pay gap to non-wage amenities broadly defined, \cite{LeBarbanchon_Rathelot_Roulet_2021_QJE} find that commute valuation explains 10 to 14 percent of the residualized gap in France, \cite{FolkeRickne2022} show that workplace sexual harassment pushes women out of male-dominated high-wage jobs, and \cite{WiswallZafar2018} find that preferences over earnings growth, job stability, and hours flexibility explain at least a quarter of the early-career gap.\footnote{%
\cite{MasPallais2017} estimate that workers are willing to give up about 8 percent of wages on average to work from home, with larger valuations among women, especially mothers of young children.}
Bringing administrative injury claims into the AKM decomposition shows that physical workplace safety accounts for a meaningful share of the employer--occupation pay gap (5 percent), while broad sorting across collective agreements and industries remains the dominant margin.

Second, we extend the compensating-differentials literature on occupational risk \citep{rosen1974hedonic,rosen1986theory}.\footnote{%
\cite{lavetti2023jep} reviews empirical challenges in estimating compensating differentials; \cite{kerndler2023occupational} examines how labor-market frictions shorten job durations and reduce employers' incentives to invest in safety.}
Earlier studies showed that risk aversion drives gender sorting across hazardous occupations \citep{DeLeireLevy2004}, that industry-level risk proxies can mask wage--risk trade-offs for women \citep{hersch1998compensating}, that worker selection biases cross-sectional estimates \citep{garen1988compensating}, and that search frictions or worker-supplied safety can obscure or invert the unconditional wage--risk correlation \citep{hwang1998hedonic,guardado2019worker}.
More recently, \cite{lavetti2025estimating} show that hedonic regressions miss true risk premiums unless they account for firm wage-setting and endogenous mobility, and \cite{lavetti2023gender} find similar compensating differentials by gender for fatal risk in Brazil and show that sorting away from risky jobs steers women into lower-paying establishments.
Closest to our injury measure, \cite{BiroEtAl2026} build a bias-corrected firm-level AKM index of non-fatal injury risk for blue-collar workers in Hungary and show that compensating differentials strengthen in tighter labor markets while high-risk firms still undercompensate workers.
We likewise find no significant gender difference in risk pricing for non-fatal workplace injuries in Italy and contribute in three ways.
We estimate bias-corrected AKM injury risk at the employer--occupation level for both men and women across blue- and white-collar jobs to capture safety differences within the same industry and occupation (complementing \cite{PicchioVanOurs2017}, who study injury severity in Italy).
We also use cross-industry collective agreements to identify pay for risk across industries net of contractual pay floors, and embed risk pricing alongside employer productivity pass-through in a decomposition of employer--occupation pay that separates within-cell pricing from sorting across contracts, industries, and employers.

\paragraph{Outline}
Section~\ref{s:data} presents the institutional setting, data, and descriptive facts, and Section~\ref{s:model} develops the model.
Sections~\ref{s:empirics} and~\ref{s:results} describe the empirical strategy and main results, Section~\ref{s:additional} reports robustness checks, Section~\ref{sec:welfare} evaluates euro magnitudes and welfare implications, and Section~\ref{s:conclusion} concludes.

\section{Institutional setting and facts on the injury gap}\label{s:data}

\subsection{Workplace injury insurance in Italy}

In Italy, a work injury is defined legally as an event occurring ``for cause and on the occasion of work,'' which requires a direct or indirect link between the worker's job and the harm.
Historically, this covered sudden physical accidents, but the definition has gradually expanded to include work-related strain and, since a 2000 reform (D.Lgs.\ 38/2000), commuting accidents (\emph{infortuni in itinere}) between home and the workplace.

Private-sector employees are covered by mandatory public insurance run by the National Institute for Insurance against Occupational Accidents and Diseases (INAIL), which funds medical treatment and wage replacement.
Employers bear the cost of the first three days of absence.
From day 4 to day 90, INAIL pays 60 percent of the worker's average daily wage, and 75 percent from day 91 until recovery, leaving workers with substantial uncompensated earnings losses alongside physical harm.
Firms must report workplace accidents to INAIL within two days.
The Italian Social Security Institute (INPS) does not pay injury benefits itself, but it logs injury absences through notional social-security contributions so that time off work still counts toward pension accrual.

\subsection{Data and sample construction}

\paragraph{Matched employer--employee and balance-sheet records}
We use matched employer--employee administrative records from INPS archives available at the Bank of Italy for the years 2005 to 2019.
The dataset is built around a representative sample of private-sector firms (the Bank of Italy, or BdI, sample) together with the universe of multinationals operating in Italy.
For every firm in the representative sample, we observe the entire workforce and follow all employees over time, including spells at employers outside the sample.
In the main analysis we focus on firms in the representative BdI sample and drop multinationals that were not drawn into it, so that the employer panel stays nationally representative.\footnote{%
When estimating the AKM models, we keep workers' outside job spells so that mobility links across firms remain intact.}

For each employment spell, the records report gross annual earnings, full-time-equivalent (FTE) weeks worked, contract type (permanent, fixed-term, or seasonal), work schedule (full-time or part-time), the national collective bargaining agreement (CCNL), and the municipality of work.
The data also record six broad occupations: blue-collar, white-collar, middle manager, executive, apprentice, or other.
We group these tiers into two: \emph{blue-collar} jobs, which also include apprentices and the residual ``other'' category, and \emph{white-collar} jobs, which also include middle managers and executives.
We also observe worker gender, year of birth, migrant status, and province of residence.
On the employer side, INPS provides two-digit NACE Rev.~2 industry, firm age and size, and for incorporated firms we merge annual balance sheets from Cerved to obtain value added and sales.

\paragraph{Injury records}
Alongside employment spells, INPS logs absences that generate notional pension contributions, including ordinary sickness, short-time work, parental leave, and workplace injuries; we isolate work-related injuries.
Because INPS credits notional contributions in weekly units, a workplace injury enters our data only if it keeps the worker off the job for at least seven consecutive days.
Shorter accidents are compensated by INAIL but do not appear in INPS archives.

Using publicly available INAIL statistics for 2014--2018, Appendix Figure~\ref{fig:distr_by_sector_inail} checks whether this seven-day cutoff changes the sectoral composition of injuries.
The sectoral shares of injuries lasting fewer than seven days and those lasting seven days or more are very close across every NACE section.
Restricting attention to week-long spells therefore drops minor incidents without altering which industries are risky.

\paragraph{Sample restrictions and outcomes}
We keep workers aged 20 to 60 and drop spells with missing, zero, or negative earnings or FTE weeks.
When a worker holds more than one job in the same calendar year, we keep the primary spell, defined as the job with the highest real annual earnings (breaking ties by weeks worked and the older employer identifier).

We focus on two annual outcomes.
Wages are measured as log real FTE weekly earnings, computed as gross annual earnings in constant euros divided by FTE weeks worked and winsorized at the 1st and 99th percentiles within each year.\footnote{%
FTE weeks multiply actual weeks worked by the ratio of contractual part-time hours to full-time hours under the worker's collective agreement.
Without overtime, FTE weekly earnings correspond to a wage rate.
Unobserved differences in overtime hours or work timing between men and women may still add measurement error \citep{Goldin2014}.}
Injury is a binary indicator equal to one if the worker experiences at least one recorded workplace injury (lasting at least seven days) at their primary employer in that year.

Our tables report statistics for three nested samples.
The \emph{Full INPS} sample includes all person-years across the careers of workers who ever appear in a BdI firm after data cleaning (118.9 million person-years and 13.5 million workers); we use this full panel to estimate the AKM fixed effects.
The \emph{BdI sample} restricts the panel to spells inside the representative firm sample (54.3 million person-years, 9.0 million workers, and roughly 107,000 firms).
The \emph{Dual connected} sample further limits the BdI panel to employer--occupation cells (blue- or white-collar groups within a firm) that belong to the largest connected components for both men and women (48.3 million person-years across 76,386 firms and 102,241 cells, or 86 percent of male, 94 percent of female, and 89 percent of all BdI person-years).

\subsection{Descriptive statistics}

\paragraph{Sample composition}
Table~\ref{tab:descriptives} summarizes the three samples by gender.
In the full INPS register (columns 1 and 2), men are slightly older than women (39.7 against 38.3 years) and earn substantially more.
Real annual earnings average 26,627 euros for men and 17,744 euros for women, and the gap in log FTE weekly wages is 18.8 log points (6.263 against 6.075).
Women work part-time far more often than men (37.6 against 9.2 percent), hold permanent contracts less often (74.6 against 80.7 percent), and are more concentrated in the Center--North and in services.
Men are much more likely to work in industry (43.5 against 26.4 percent) and construction (6.5 against 1.0 percent).

\begin{table}[!htb]
\caption{Descriptive statistics of the samples}
\begingroup
\setlength{\tabcolsep}{3pt}
\begin{tabular*}{\textwidth}{@{\extracolsep{\fill}}p{4.2cm}cccccc@{}}
\toprule
& \multicolumn{2}{c}{Full INPS} & \multicolumn{2}{c}{BdI sample} & \multicolumn{2}{c}{Dual connected} \\
\cmidrule(lr){2-3}\cmidrule(lr){4-5}\cmidrule(lr){6-7}
& Men & Women & Men & Women & Men & Women \\
& (1) & (2) & (3) & (4) & (5) & (6) \\
\midrule
Age & 39.66 & 38.31 & 41.32 & 40.03 & 41.34 & 40.01 \\
Immigrant & 0.120 & 0.111 & 0.092 & 0.095 & 0.087 & 0.097 \\
Real annual earnings (EUR) & 26,627 & 17,744 & 30,192 & 19,835 & 31,319 & 19,993 \\
Weeks worked & 41.21 & 33.90 & 44.52 & 36.38 & 44.48 & 36.32 \\
Log weekly wage & 6.263 & 6.075 & 6.353 & 6.139 & 6.382 & 6.144 \\
Part-time & 0.092 & 0.376 & 0.067 & 0.376 & 0.070 & 0.373 \\
Permanent contract & 0.807 & 0.746 & 0.859 & 0.809 & 0.854 & 0.802 \\
Any absence event & 0.259 & 0.268 & 0.297 & 0.313 & 0.294 & 0.321 \\
Injury & 0.0254 & 0.0147 & 0.0262 & 0.0174 & 0.0250 & 0.0182 \\
Sickness & 0.1010 & 0.1039 & 0.1020 & 0.1117 & 0.0959 & 0.1147 \\
Centre-North & 0.819 & 0.879 & 0.813 & 0.883 & 0.836 & 0.888 \\
South & 0.181 & 0.121 & 0.187 & 0.117 & 0.164 & 0.112 \\
Industry & 0.435 & 0.264 & 0.523 & 0.325 & 0.509 & 0.321 \\
Construction & 0.065 & 0.010 & 0.029 & 0.005 & 0.022 & 0.005 \\
Knowledge-int. services & 0.108 & 0.166 & 0.081 & 0.101 & 0.091 & 0.096 \\
Other services & 0.392 & 0.561 & 0.367 & 0.569 & 0.379 & 0.578 \\
Firm size (employees) & 13.4 & 14.1 & 26.8 & 27.0 & 33.8 & 33.8 \\
\midrule
Workers & 8,152,255 & 5,348,091 & 5,498,986 & 3,493,620 & 4,833,524 & 3,329,577 \\
Firms & 1,311,798 & 1,131,361 & 106,526 & 104,551 & 76,386 & 76,386 \\
Employer--occupation cells & 1,646,534 & 1,429,367 & 169,084 & 161,331 & 102,241 & 102,241 \\
Person-years & 74,081,953 & 44,823,521 & 34,706,761 & 19,564,069 & 29,861,571 & 18,388,533 \\
\bottomrule
\end{tabular*}
\endgroup

\par
\note[Note]{
The table reports person-year means by gender over 2005--2019 for workers aged 20--60.
Columns 1 and 2 cover the full INPS sample, which follows every worker ever employed at a firm in the representative Bank of Italy (BdI) sample, including job spells at outside employers.
Columns 3 and 4 restrict the sample to spells at firms in the representative BdI sample.
Columns 5 and 6 further restrict to employer--occupation cells in the BdI sample that belong to the dual-connected sample, defined as the intersection of the largest connected components for men and women.
Firm size is the mean employer headcount, trimmed at the 99th percentile.
The lower block reports counts of distinct workers, firms, employer--occupation cells, and person-years in each sample.}
\label{tab:descriptives}
\end{table}

In the full register, 2.54 percent of men and 1.47 percent of women experience a workplace injury each year.
Men's injury rate is 1.07 percentage points higher, or about 1.7 times the female rate.
Over time in the BdI sample, male injury rates declined from 3.4 percent in 2005--2007 to 2.3 percent in 2013 and hovered around 2.1 percent through 2019, whereas female rates declined more modestly from 2.0 to 1.5 percent (Appendix Figure~\ref{fig:injuries_over_time_gender_pct}).
Men are also nearly twice as likely to be injured more than once over 2005--2019: 3.3 percent of men experience multiple accidents, compared with 1.8 percent of women (Appendix Figure~\ref{fig:repeat_injury_gender_panel}).

Restricting to the representative BdI sample (columns 3 and 4) and then to the dual-connected sample (columns 5 and 6) selects larger, more industrial employers and fewer small construction firms, alongside better-paid, more stable jobs.
In the dual-connected sample, real annual earnings reach 31,319 euros for men and 19,993 euros for women, while the weekly log wage gap widens to 21.4 log points in BdI and 23.8 log points in the dual-connected sample.
Because women work more often in manufacturing and larger firms in these two samples, female injury rates rise slightly (to 1.74 and 1.82 percent), while male rates stay around 2.5 to 2.6 percent.
As a result, the raw gender injury gap narrows from 1.07 percentage points in the full register to 0.87 percentage points in BdI and 0.67 percentage points in the dual-connected sample.

\begin{figure}[!tp]
\caption{Injury rate by worker and job characteristics, by gender}
\label{fig:panel_injury_jobchar}

\subcaptionbox{By age\label{fig:age_gender_rate_panel}}{%
  \includegraphics[scale=0.45]{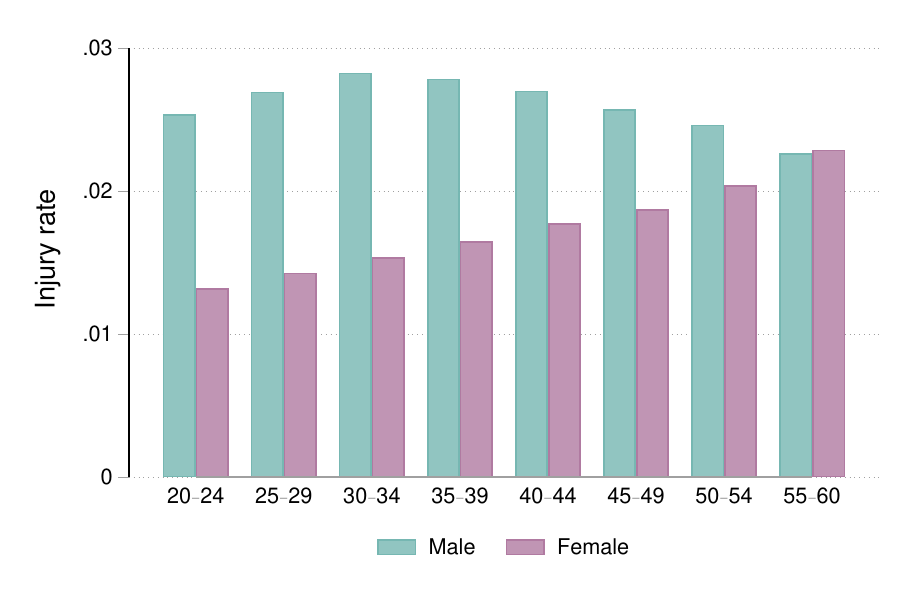}}%
\hfill
\subcaptionbox{By wage decile\label{fig:wage_gender_rate_panel}}{%
  \includegraphics[scale=0.45]{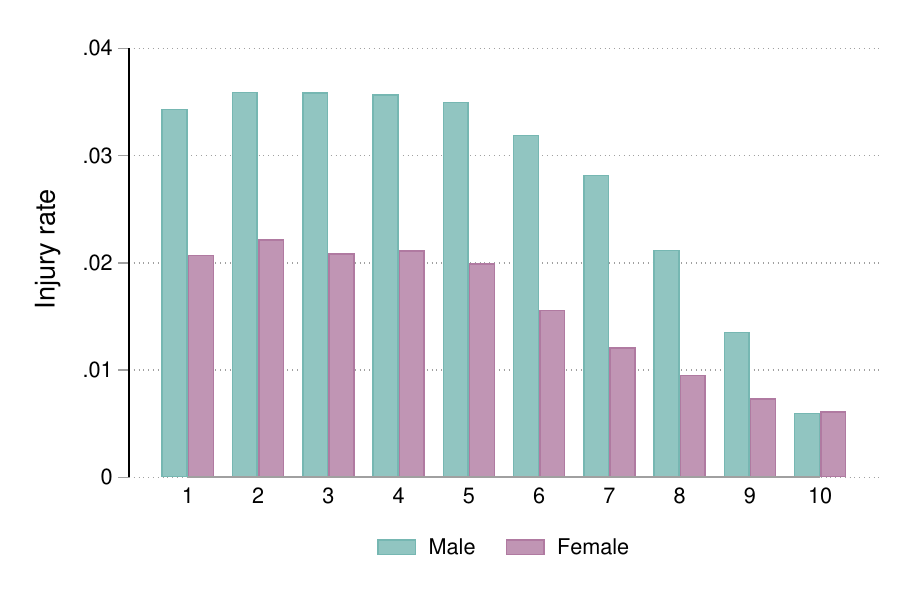}}\\[1em]

\subcaptionbox{By firm size\label{fig:rate_firmsize_gender_panel}}{%
  \includegraphics[scale=0.45]{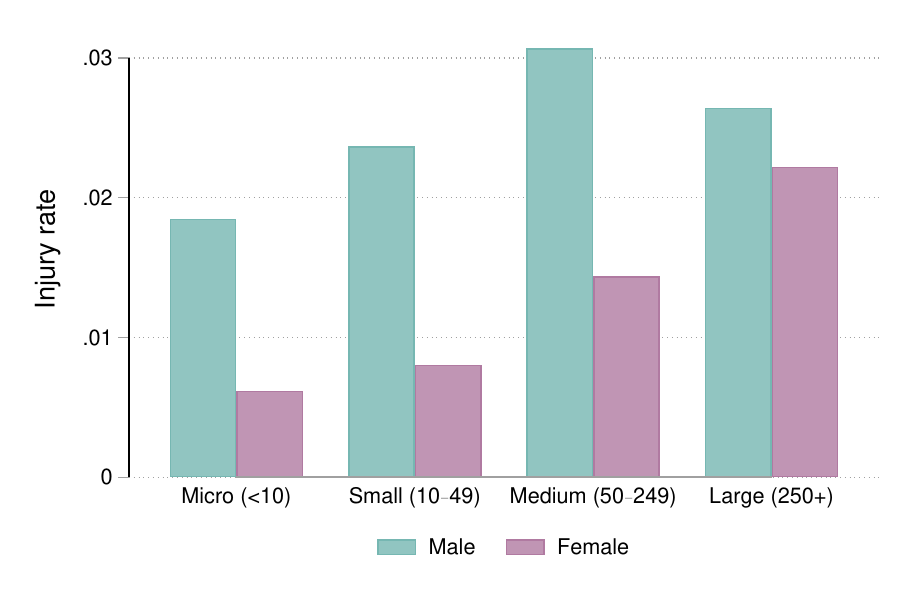}}%
\hfill
\subcaptionbox{By occupation\label{fig:occup_gender_rate_panel}}{%
  \includegraphics[scale=0.45]{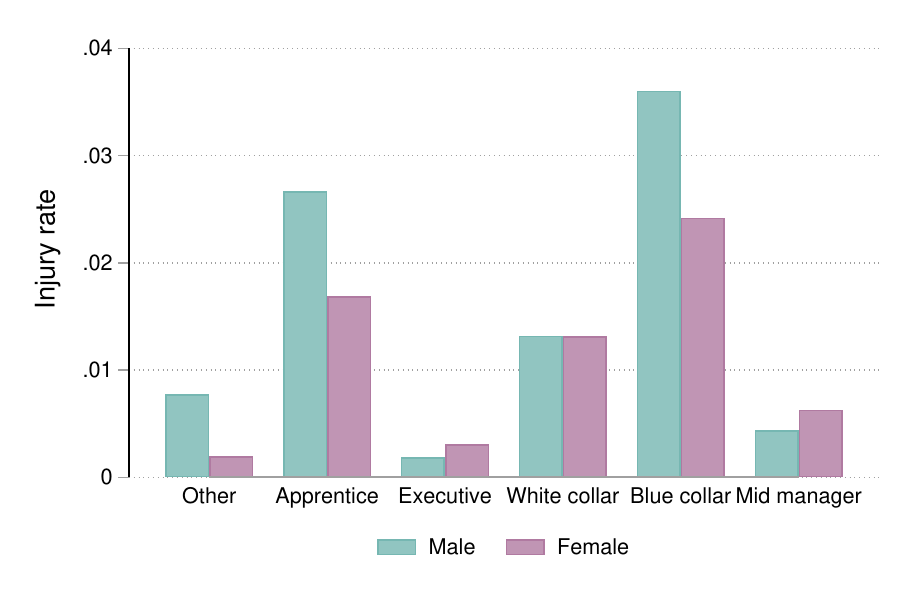}}\\[1em]

\subcaptionbox{By industry\label{fig:broadind_gender_rate_panel}}{%
  \includegraphics[scale=0.45]{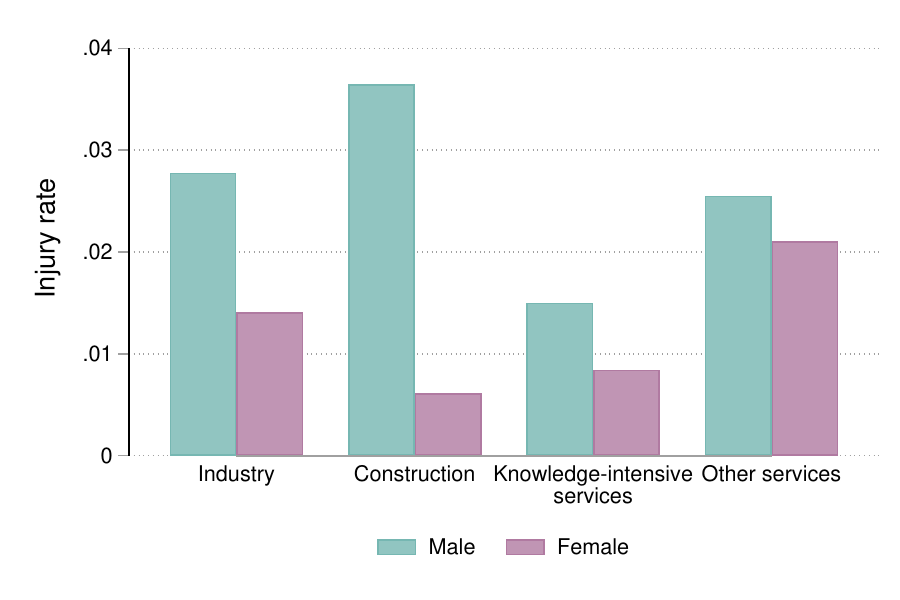}}%
\hfill
\subcaptionbox{By geographical area\label{fig:area_gender_rate_panel}}{%
  \includegraphics[scale=0.45]{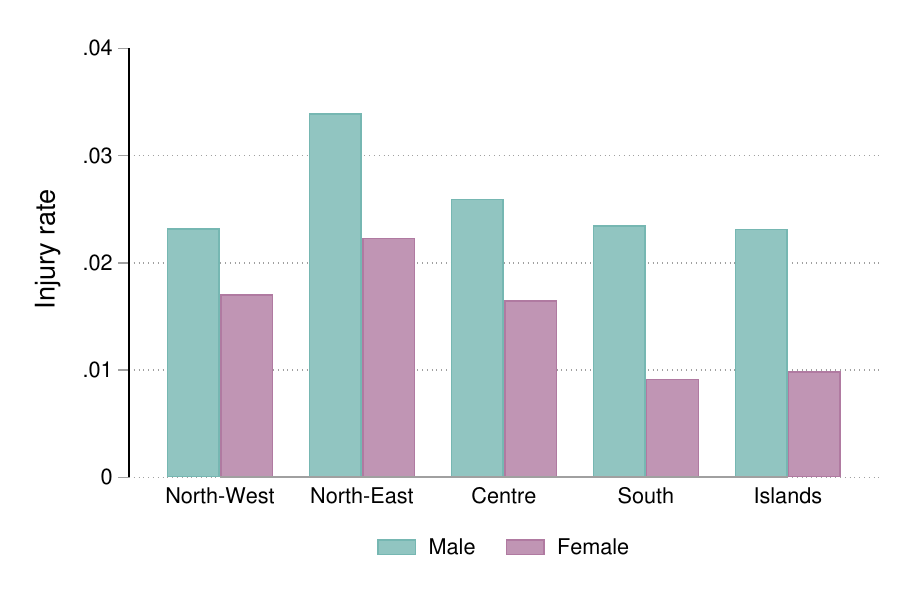}}%

\note[Note]{
The figure reports average annual injury rates by gender across worker and job characteristics in the BdI sample (2005--2019).
Panel A groups workers into five-year age bins.
Panel B reports rates across deciles of the pooled full-time-equivalent weekly wage distribution.
Panel C groups firms into micro ($<$10 employees), small (10--49), medium (50--249), and large (250+).
Panel D distinguishes six occupational categories: other, apprentice, executive, white-collar, blue-collar, and middle manager.
Panel E groups two-digit NACE Rev.~2 industries into four broad sectors: industry (mining and manufacturing), construction, knowledge-intensive services, and other services.
Panel F reports rates by Italian macro-area.
An injury is defined as at least one work-related accident generating notional INPS contributions, which corresponds to an absence of seven or more consecutive days.}
\end{figure}

\paragraph{Injury rates across workers and jobs}
Figure~\ref{fig:panel_injury_jobchar} shows how annual injury rates vary with worker and job characteristics in the BdI sample.
Injury risk varies sharply with worker characteristics in ways that confound simple cross-sectional wage comparisons.
By age (Panel A), men's injury rate peaks at 2.8 percent in their early thirties and declines to 2.3 percent among workers aged 55 to 60.
Women's rate moves the other way, rising steadily from 1.3 percent at ages 20--24 to 2.3 percent at ages 55--60, so the gender gap disappears among older workers.
By pay (Panel B), injury risk falls sharply across the pooled weekly wage distribution: it stays around 3.5 percent for men and 2.1 percent for women throughout the bottom five deciles, then drops to 0.6 percent for both genders in the top decile.
Because higher-earning workers hold much safer jobs, the raw correlation between wages and injury risk is negative, which is why our empirical design must control for worker heterogeneity.

Just as important for our empirical design, injury risk varies widely across occupations, sectors, and specific employers.
Across firm sizes (Panel C), men's rates peak in medium-sized firms of 50--249 employees (3.1 percent, against 1.8 percent in micro firms and 2.6 percent in large firms), while women's rates rise steadily from 0.6 percent in micro firms to 2.2 percent in large firms.
Manual work accounts for most of the gender gap in accidents (Panel D): blue-collar workers face annual rates of 3.6 percent for men and 2.4 percent for women, and apprentices face 2.7 and 1.7 percent.
By contrast, white-collar men and women have the exact same injury rate (1.3 percent), and rates among middle managers and executives stay below 0.7 percent.
Separating blue- and white-collar jobs within each employer therefore removes a major source of within-firm risk heterogeneity.

Across broad sectors (Panel E), the gap is widest in construction (3.6 against 0.6 percent) and in mining and manufacturing (2.8 against 1.4 percent).
Other services, which include retail, hospitality, and transport, have high rates for both genders (2.6 and 2.1 percent), whereas knowledge-intensive services are much safer (1.5 and 0.8 percent).
Regionally, rates are highest for both genders in the industrialized North-East (Panel F).

Additional breakdowns in the appendix reinforce these patterns across contract types, detailed industries, and individual employers.
Permanent employees have higher annual injury rates than temporary workers (2.8 against 1.7 percent for men, and 1.9 against 0.9 percent for women; Appendix Figure~\ref{fig:panel_injury_perm_parttime}), consistent with longer annual time at work and with \cite{PicchioVanOurs2017}.
Full-time schedules carry higher rates for men (2.7 against 1.9 percent) and slightly lower rates for women (1.6 against 2.0 percent).
Across 34 detailed industries (Appendix Figure~\ref{fig:industry_rate}), injury risk peaks in heavy industry and construction for men (up to 5.0 percent in metals), and in water and waste, hospitality, public services, and retail for women (2.1 to 3.6 percent).
Finally, accidents cluster heavily in a subset of employers: among BdI firms with at least one injury over 2005--2019, 30 percent record just one accident whereas 16 percent record more than ten (Appendix Figure~\ref{fig:firm_injury_dist}); firm-level safety records therefore capture substantial risk variation beyond industry averages.

\FloatBarrier
\section{A model of risk pay and job choice}\label{s:model}

To interpret wage--risk slopes, job sorting, and our pay decompositions, we develop a simple model of wage bargaining and job choice (proofs are in Appendix~\ref{app:proofs}).
Consider a metal manufacturer that staffs both a risky machine job and a safe office job.
The machine job can pay more for two reasons: the employer spends less on workplace safety, which leaves more match surplus to divide with the worker, and the wage bargain compensates the worker for part of the expected injury harm.
Meanwhile, the office job may pay more for reasons unrelated to safety, such as the skills it requires.
Workers choose among the jobs open to them by weighing pay, injury disutility, and idiosyncratic job fit, such as commute or schedule.
Men and women can therefore end up in different jobs because they receive different shares of match surplus, face different injury costs, value non-risk job attributes differently, or receive different offers.

\subsection{Pay at a bundle}\label{ss:pay}

Define a bundle $(f,j)$ as job $j$ at employer $f$, such as a machine-operator position at a given metal manufacturer.
Worker $i$ has efficiency $A_i>0$.
Per unit of efficiency, bundle $(f,j)$ produces output $Y(z_f)+y_j$ and requires employer safety expenditure $C(h_{fj})$, where $z_f$ denotes employer productivity, $y_j$ captures job-specific output unrelated to safety (such as skill requirements reflected in Italian collective-agreement job grades), and $h_{fj}$ is the annual probability of injury in the bundle.
Workplace risk $h_{fj}$ is a property of the bundle (net of any worker-specific baseline propensity to have accidents), so men and women working in the same bundle face the same workplace hazard.
Output increases with productivity, $Y'(z)>0$, while safety spending declines with risk, $C'(h)<0$, because tolerating a higher accident rate requires less investment in prevention.

A worker of gender $g\in\{M,F\}$ has outside payoff $B_g$ and bears a monetary injury cost $V_g(h_{fj})$ that increases with risk, $V_g'(h)>0$; this term is the worker's valuation of expected harm.\footnote{$V_g(h)$ represents the certainty-equivalent monetary cost of facing annual injury probability $h$, combining uncompensated earnings losses under public insurance (Section~\ref{s:data}), physical pain, and any disutility from risk. In the linear benchmark $V_g(h)=h\ell_g$, the derivative $V_g'(h)=\ell_g$ is the worker's willingness to pay to avoid one expected injury.}
Workers have linear utility in money.
Worker and employer divide the surplus of the match by Nash bargaining with worker share $\beta_g\in(0,1)$.
These payoffs are annual (to match the annual injury probability) and expressed per unit of efficiency.

\begin{assumption}[Neutral worker efficiency]\label{ass:neutral_efficiency}
Worker $i$ produces $A_i[Y(z_f)+y_j-C(h_{fj})]$, has outside payoff $A_iB_g$, and bears injury cost $A_iV_g(h_{fj})$.
\end{assumption}

A worker who is twice as efficient produces twice as much, commands twice the outside payoff, and incurs twice the injury cost in every bundle (for example, because recovery time forfeits twice as much earnings).
Efficiency therefore raises earnings across the board without altering how a worker ranks offered bundles.

Let $W_{ifj}^g$ denote the annual wage of worker $i$ of gender $g$ in bundle $(f,j)$.
Under Assumption~\ref{ass:neutral_efficiency}, the worker's net gain from the match is $W_{ifj}^g - A_i[B_g+V_g(h_{fj})]$ and the employer's profit is $A_i[Y(z_f)+y_j-C(h_{fj})] - W_{ifj}^g$.
Summing the two gives total match surplus $A_i S_{fj}^g$, where surplus per unit of efficiency is
\begin{equation}\label{eq:match_surplus}
S_{fj}^g
\equiv Y(z_f)+y_j-C(h_{fj})-B_g-V_g(h_{fj}).
\end{equation}
For any match with positive surplus, Nash bargaining chooses $W_{ifj}^g$ to maximize the generalized Nash product $\bigl(W_{ifj}^g - A_i[B_g+V_g(h_{fj})]\bigr)^{\beta_g}\bigl(A_i[Y(z_f)+y_j-C(h_{fj})] - W_{ifj}^g\bigr)^{1-\beta_g}$.
The first-order condition pays the worker her reservation payoff (covering both her outside option $A_i B_g$ and expected injury cost $A_i V_g(h_{fj})$) plus a share $\beta_g$ of total surplus, giving $W_{ifj}^g = A_i R_{fj}^g$, where the wage per unit of efficiency is
\begin{equation}\label{eq:job_wage_index}
R_{fj}^g
\equiv B_g+V_g(h_{fj})+\beta_g S_{fj}^g
=(1-\beta_g)\bigl[B_g+V_g(h_{fj})\bigr]
+\beta_g\bigl[Y(z_f)+y_j-C(h_{fj})\bigr].
\end{equation}

\begin{proposition}[Log wages and bundle pay]\label{prop:log_akm}
Under Assumption~\ref{ass:neutral_efficiency}, Nash bargaining yields
\[
\log W_{ifj}^g
=\underbrace{\log A_i}_{\alpha_i}
+\underbrace{\log R_{fj}^g}_{\rho_{fj}^g},
\]
and bundle pay $\rho_{fj}^g$ rises with productivity, job output, and injury risk:
\begin{equation}\label{eq:log_slope}
\begin{gathered}
\frac{\partial\rho_{fj}^g}{\partial z_f}
=\frac{\beta_gY'(z_f)}{R_{fj}^g}>0,
\qquad
\frac{\partial\rho_{fj}^g}{\partial y_j}
=\frac{\beta_g}{R_{fj}^g}>0,
\\
\frac{\partial\rho_{fj}^g}{\partial h_{fj}}
=\frac{-\beta_gC'(h_{fj})+(1-\beta_g)V_g'(h_{fj})}{R_{fj}^g}>0.
\end{gathered}
\end{equation}
\end{proposition}

A riskier job saves the employer safety expenditure, so net output rises and the worker receives a share $\beta_g$ of that saving; at the same time, higher risk raises the worker's injury cost, of which the wage covers a share $1-\beta_g$.
Suppose $\beta_g=0.3$ and a risky job saves the employer 100 euros in safety spending while imposing 200 euros of expected injury cost on the worker.
The wage rises by $0.3\times100+0.7\times200=170$ euros: 30 euros from shared safety savings plus 140 euros of direct risk compensation.
Wage data reveal only their sum.\footnote{We take each bundle's risk $h_{fj}$ as given by its technology and organization rather than chosen separately to maximize each match's bilateral surplus. If an employer instead chose $h_{fj}$ to maximize~\eqref{eq:match_surplus} for a single worker type at an interior optimum, $-C'(h_{fj}) = V_g'(h_{fj})$ and equation~\eqref{eq:log_slope} would collapse to $V_g'(h_{fj})/R_{fj}^g$.}

Equation~\eqref{eq:log_slope} also shows why the log risk slope $\partial\rho_{fj}^g/\partial h_{fj}$ can differ across genders: bargaining power $\beta_g$, marginal injury cost $V_g'$, and the baseline pay level $R_{fj}^g$ in the denominator all enter.
Mechanically, a 500-euro premium amounts to 2 percent of a 25{,}000-euro wage but only 1 percent of a 50{,}000-euro wage, so log risk slopes are flatter at more productive employers and in higher-paying jobs.
For the same reason, when women earn less than men, equal log slopes imply a smaller euro premium for women.

\subsection{Job choice}\label{ss:choice}

Worker $i$ chooses from a given set of available bundles $\mathcal O_i^g$.
For each bundle $(f,j)$, she draws an idiosyncratic fit $a_{ifj}^g$ (per unit of efficiency) that reflects non-risk features such as commute, schedule, and workplace environment.
Anticipating the bargained pay $R_{fj}^g$ in~\eqref{eq:job_wage_index}, the worker values bundle $(f,j)$ at
\[
\mathcal U_{ifj}^g
=R_{fj}^g-V_g(h_{fj})+a_{ifj}^g
=B_g+\beta_g S_{fj}^g+a_{ifj}^g,
\]
and selects the highest-utility bundle in $\mathcal O_i^g$ provided it exceeds the outside option $B_g$.\footnote{Because workers choose a bundle before bargaining without recall of forgone offers and employers do not observe $a_{ifj}^g$, neither competing offers nor idiosyncratic fit enter the bargained wage \citep{CardCardosoKline2016}. We take employers' offers $\mathcal O_i^g$ as given and do not model vacancy creation or market clearing.}
Since $B_g$ is common across options, workers rank bundles by $\beta_g S_{fj}^g+a_{ifj}^g$.
Proposition~\ref{prop:endogenous_sorting} compares a safe and a risky bundle to connect the risk premium in wages to job sorting.

\begin{proposition}[Pay premium and risky-job choice]\label{prop:endogenous_sorting}
Consider two bundles $s$ (safe) and $r$ (risky) with injury risks $h_r>h_s$. Then:
\begin{enumerate}[label=(\roman*)]
\item the wage premium of the risky bundle net of its additional injury cost equals the worker's share of the surplus difference,
\[
\bigl(R_r^g-R_s^g\bigr)-\bigl[V_g(h_r)-V_g(h_s)\bigr]=\beta_g\bigl(S_r^g-S_s^g\bigr);
\]
\item if the relative idiosyncratic fit $a_{ir}^g-a_{is}^g$ has continuous distribution $F_g$, the share of gender-$g$ workers choosing $r$ when both bundles are available is
\begin{equation}\label{eq:risky_job_share}
P_g(r\mid r,s\text{ available})
=1-F_g\bigl(-\beta_g(S_r^g-S_s^g)\bigr).
\end{equation}
\end{enumerate}
\end{proposition}

\begin{figure}[t]
\centering
\caption{Bargained risk pay and partial compensation}
\label{fig:model_risk_pay}
\includegraphics[width=0.88\linewidth]{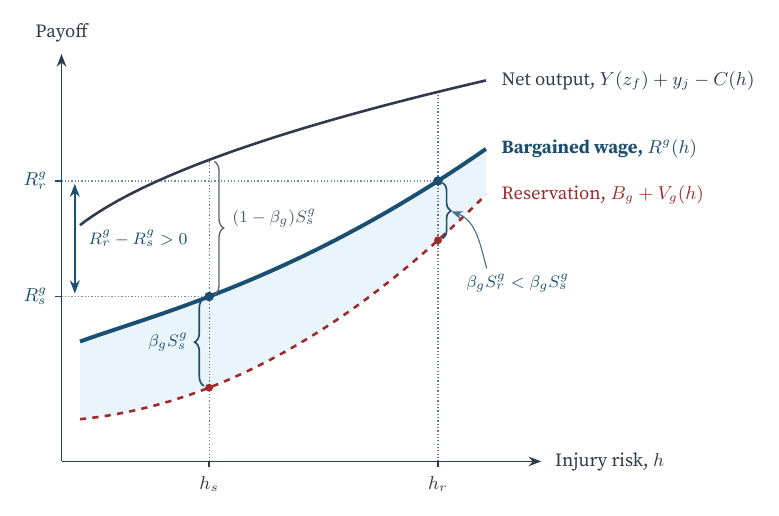}
\note[Note]{
Annual payoffs per unit of efficiency against bundle injury risk $h$ (holding $z_f$ and $y_j$ fixed), drawn for illustrative concave net output ($C'(h)<0$) and convex injury cost ($V_g'(h)>0$).
The shaded region is the worker's surplus share $\beta_g S^g(h)$.
Between safe bundle $h_s$ and risky bundle $h_r$, extra injury harm exceeds the employer's safety savings, so the wage rises ($R_r^g > R_s^g$) by less than the added harm and the worker's net surplus falls ($\beta_g S_r^g < \beta_g S_s^g$).
A positive risk premium therefore coexists with incomplete compensation: lowering risk from $h_r$ to $h_s$ lowers wages while raising worker welfare.}
\end{figure}

Whenever a risky bundle's extra injury cost exceeds its extra net output, total surplus is lower ($S_r^g < S_s^g$).
By part~(i), its wage premium then falls short of the extra injury harm even when the premium is positive, as Figure~\ref{fig:model_risk_pay} illustrates.
In the numerical example above, the risky job pays 170 euros more than the safe job while adding 200 euros in injury cost, so $\beta_g(S_r^g-S_s^g) = -30$ euros.
A worker still takes it if the relative fit $a_{ir}^g-a_{is}^g$ exceeds 30 euros, say because of a shorter commute.
A positive wage--risk slope in the data thus does not imply full compensation for injury harm.

Sorting in~\eqref{eq:risky_job_share} can differ by gender for several reasons.
Higher injury disutility reduces the risky bundle's surplus, less favorable non-risk fit shifts $F_g$, and bargaining power $\beta_g$ scales how much of the surplus difference reaches the worker.
Even with identical preferences and fit, employment shares still diverge if employers make different offers $\mathcal O_i^g$, for instance offering machine jobs mainly to men.
Differences in job allocation across men and women therefore mix preferences, bargaining power, and job offers.

\subsection{From bundles to observed cells}\label{ss:cells}

In practice, administrative records observe jobs within an employer only at the level of broad occupational groups (blue-collar and white-collar, as defined in Section \ref{s:data}).
We call each employer--occupation pair $(f,o)$ a cell.
Inside cell $(f,o)$, let $s_{j\mid fo}^g$ denote gender $g$'s employment share in bundle $j\in o$ and $s_{j\mid fo}$ the pooled share.
Using log bundle pay $\rho_{fj}^g=\log R_{fj}^g$ from Proposition~\ref{prop:log_akm}, pooled cell risk and gender-specific cell pay are the employment-weighted averages
\[
h_{fo}\equiv\sum_{j\in o}s_{j\mid fo}h_{fj},
\qquad
\rho_{fo}^g\equiv\sum_{j\in o}s_{j\mid fo}^g\rho_{fj}^g.
\]
When men and women work in every bundle inside cell $(f,o)$, the pay gap there splits into same-bundle pay differences and within-cell task allocation:
\begin{equation}\label{eq:cell_gap}
\rho_{fo}^M-\rho_{fo}^F
=\underbrace{\sum_{j\in o}s_{j\mid fo}^M\bigl(\rho_{fj}^M-\rho_{fj}^F\bigr)}_{\text{pay schedule, same bundle}}
+\underbrace{\sum_{j\in o}\bigl(s_{j\mid fo}^M-s_{j\mid fo}^F\bigr)\rho_{fj}^F}_{\text{within-cell task allocation}}.
\end{equation}
In a standard employer-level model, any pay difference between men on the shop floor and women in the office of the same firm enters the within-firm pay gap.
Splitting each employer into blue- and white-collar cells moves that difference into the allocation component; only finer task sorting within broad occupation $o$ remains inside $\rho_{fo}^M-\rho_{fo}^F$.

Let $\mathcal C$ be the set of dual-gender cells employing both men and women, and let $\omega_{fo}^g$ be the share of gender-$g$ workers on $\mathcal C$ employed in $(f,o)$.
Defining mean cell pay on $\mathcal C$ as $\bar\rho_g^{\mathcal C}\equiv\sum_{(f,o)\in\mathcal C}\omega_{fo}^g\rho_{fo}^g$, the gender gap decomposes as
\begin{equation}\label{eq:job_level_decomposition}
\bar\rho_M^{\mathcal C}-\bar\rho_F^{\mathcal C}
=\underbrace{\sum_{(f,o)\in\mathcal C}\omega_{fo}^M(\rho_{fo}^M-\rho_{fo}^F)}_{\text{pay schedule}\;(\mathcal P)}
+\underbrace{\sum_{(f,o)\in\mathcal C}(\omega_{fo}^M-\omega_{fo}^F)\rho_{fo}^F}_{\text{allocation}\;(\mathcal A)}.
\end{equation}
For instance, if 60 percent of men and 20 percent of women work in a blue-collar cell that pays women 10 log points more than a white-collar one, allocation alone produces a 4 log-point gap even when men and women earn identical pay in both.
This decomposition is restricted to the common support $\mathcal C$ because female pay is unobserved in all-male cells and male pay is unobserved in all-female ones.
Complete segregation into single-gender cells therefore falls outside~\eqref{eq:job_level_decomposition} \citep{Nopo2008}.

\subsection{The cell regression}\label{ss:akm_micro}

To relate cell pay to employer productivity and workplace safety, we estimate separately by gender
\begin{equation}\label{eq:psi_linear_cell}
\rho_{fo}^g
=a_o^g+t_{k(f,o)}^g+\gamma_g z_f+\delta_g h_{fo}+u_{fo}^g,
\end{equation}
where $a_o^g$ are occupation fixed effects, $t_{k(f,o)}^g$ are fixed effects for the cell's pay-setting unit (such as a collective agreement or industry), and $u_{fo}^g$ is the residual.
Here $a_o^g$ absorbs average blue- versus white-collar pay differences from job-specific output $y_j$, while $t_k^g$ absorbs broader institutional pay levels, so $\gamma_g$ and $\delta_g$ compare employers within the same occupation and pay-setting unit.
In our Italian setting, the pay-setting unit is the national collective agreement (CCNL), which spans multiple two-digit industries and therefore holds bargaining institutions fixed without absorbing cross-industry variation in risk (Section~\ref{ss:cell_empirics}).

Because the log risk slope in~\eqref{eq:log_slope} varies with baseline pay $R_{fj}^g$, the linear coefficient $\delta_g$ is an average across cells rather than a single structural derivative.
In cross-cell comparisons, $\delta_g$ can also reflect within-cell task composition~\eqref{eq:cell_gap} or other workplace disamenities that covary with injury risk, such as shift work or physical strain.

Both the male and female regressions in~\eqref{eq:psi_linear_cell} are run on the dual-gender cells $\mathcal C$ and weighted by pooled employment $N_{fo}$.
With a common sample and common weights, $\delta_M-\delta_F$ equals the slope on $h_{fo}$ from regressing the within-cell pay gap $\rho_{fo}^M-\rho_{fo}^F$ directly on the same covariates.
Slope differences therefore compare men and women inside the same workplaces instead of mixing pay schedules with gender-specific weights.

\subsection{Decomposing the gender gap in cell pay}\label{ss:accounting}

Substituting the cell regression~\eqref{eq:psi_linear_cell} into $\mathcal P$ and $\mathcal A$ from~\eqref{eq:job_level_decomposition} gives
\begin{equation}\label{eq:KOB_full}
\begin{aligned}
\mathcal P
&=\underbrace{\textstyle\sum_{f,o}\omega_{fo}^M(b_{fo}^M-b_{fo}^F)}_{\text{occupation and unit}}
+\underbrace{(\gamma_M-\gamma_F)\bar z_M}_{\text{productivity}}
+\underbrace{(\delta_M-\delta_F)\bar h_M}_{\text{injury risk}}
+\underbrace{\textstyle\sum_{f,o}\omega_{fo}^M(u_{fo}^M-u_{fo}^F)}_{\text{remainder}},\\[4pt]
\mathcal A
&=\underbrace{\textstyle\sum_o(\pi_o^M-\pi_o^F)a_o^F}_{\text{occupation}}
+\underbrace{\textstyle\sum_k(\lambda_k^M-\lambda_k^F)t_k^F}_{\text{unit}}
+\underbrace{\gamma_F(\bar z_M-\bar z_F)}_{\text{productivity}}\\[2pt]
&\quad
+\underbrace{\delta_F(\bar h_M-\bar h_F)}_{\text{injury risk}}
+\underbrace{\textstyle\sum_{f,o}(\omega_{fo}^M-\omega_{fo}^F)u_{fo}^F}_{\text{remainder}},
\end{aligned}
\end{equation}
where $b_{fo}^g\equiv a_o^g+t_{k(f,o)}^g$.\footnote{Adding a constant $c_g$ to all $a_o^g$ and subtracting $c_g$ from all $t_k^g$ leaves the regression unchanged. Inside $\mathcal P$, male employment shares sum to one, so this shift moves $c_M-c_F$ between the occupation and unit terms and only their sum $b_{fo}^g$ is identified. Inside $\mathcal A$, the share differences $\pi_o^M-\pi_o^F$ and $\lambda_k^M-\lambda_k^F$ sum to zero, so $c_F$ cancels out and occupation and unit sorting appear separately.}
Here $\pi_o^g$ and $\lambda_k^g$ are gender $g$'s employment shares on $\mathcal C$ in occupation $o$ and pay-setting unit $k$, and $\bar z_g$ and $\bar h_g$ are gender $g$'s employment-weighted averages of productivity and injury risk on $\mathcal C$.

The totals $\mathcal P$ and $\mathcal A$ are fixed by cell pay $\rho_{fo}^g$ and employment shares $\omega_{fo}^g$ in~\eqref{eq:job_level_decomposition}; the regression~\eqref{eq:psi_linear_cell} only partitions each total across covariates and residuals, so changing the regression specification leaves $\mathcal P$ and $\mathcal A$ unchanged.
Because the regressions use pooled weights $N_{fo}$, the residual terms in~\eqref{eq:KOB_full} do not vanish.
In $\mathcal A$, a positive remainder means men work in cells that pay more than occupation, pay-setting unit, productivity, and injury risk predict.

\paragraph{Where allocation happens}
For $x_{fo}\in\{z_f, h_{fo}\}$, let $\bar x_k$ be the $N_{fo}$-weighted mean of $x_{fo}$ in pay-setting unit $k$, and let $\bar x_{kc}$ be its mean in unit $k$ and industry $c$.
Then the mean gender gap $\bar x_M-\bar x_F$ splits into three margins:
\begin{equation}\label{eq:allocation_split}
\bar x_M-\bar x_F
=\underbrace{\textstyle\sum_k(\lambda_k^M-\lambda_k^F)\,\bar x_{k}}_{\text{between units}}
+\underbrace{\textstyle\sum_{f,o}(\omega_{fo}^M-\omega_{fo}^F)(\bar x_{kc}-\bar x_{k})}_{\text{between industries within unit}}
+\underbrace{\textstyle\sum_{f,o}(\omega_{fo}^M-\omega_{fo}^F)(x_{fo}-\bar x_{kc})}_{\text{within unit and industry}},
\end{equation}
where $k=k(f,o)$ and $c=c(f)$ (when the unit is the industry, the middle term vanishes).
The third term captures sorting across employers and occupations within the same unit and industry.
If two metalworking plants both hire blue-collar workers and one has twice the injury rate of the other, an industry-by-occupation risk proxy treats them identically; only linked employer injury records tell them apart.

Because $\gamma_F$ and $\delta_F$ in~\eqref{eq:psi_linear_cell} are estimated from within-unit variation, the second and third terms of~\eqref{eq:allocation_split} apply those slopes on the same margin where they are identified.
Applying those slopes to the first term instead extrapolates within-unit slopes across units.
Combining the between-unit terms for productivity and risk with $\sum_k(\lambda_k^M-\lambda_k^F)t_k^F$ in $\mathcal A$ gives total sorting across pay-setting units:
\begin{equation}\label{eq:unit_total}
\mathcal A_{\mathrm{unit}}
\equiv\sum_k(\lambda_k^M-\lambda_k^F)\bigl[t_k^F+\gamma_F\bar z_k+\delta_F\bar h_k\bigr]
=\sum_k(\lambda_k^M-\lambda_k^F)\bigl[\bar\rho_k^F-\bar a_k^F\bigr],
\end{equation}
where $\bar\rho_k^F$ and $\bar a_k^F$ are the $N_{fo}$-weighted means of female cell pay and occupation fixed effects in unit $k$, and the second equality holds because regression residuals average zero within every unit.
Notice that $\gamma_F$ and $\delta_F$ drop out of the right-hand side of~\eqref{eq:unit_total}, entering only indirectly through $\bar a_k^F$.
Total sorting across pay-setting units therefore barely depends on how those slopes are estimated, even though splitting it into institutional pay floors, productivity, and risk rests on extrapolation.

\section{Empirical strategy}\label{s:empirics}

\subsection{Employer--occupation cells and AKM wage models}

Following Section~\ref{ss:cells} and \cite{CardCardosoKline2016}, we pair each employer $f$ with one of two broad occupational groups: \emph{white-collar} (white-collar employees, middle managers, and executives) or \emph{blue-collar} (manual workers, apprentices, and the small ``other'' category).\footnote{%
\cite{CardCardosoKline2016} group detailed ISCO occupations into predominantly male and predominantly female tiers.
Because INPS records only broad occupational tiers, the blue- versus white-collar partition is the sharpest within-firm split available across the full register.}
Separating blue- and white-collar workers inside each firm keeps manual jobs' injury risk distinct from the pay of administrative staff.

Guided by Proposition~\ref{prop:log_akm}, we estimate the two-way fixed effects wage equation separately by gender ($g \in \{M,F\}$):
\begin{equation}
\label{eq:AKMwage}
w_{it} = \alpha_i + \rho_{f(i,t),o(i,t)}^{g} + X_{it}'\phi^{g} + \varepsilon_{it},
\end{equation}
where $w_{it}$ is log real FTE weekly earnings of worker $i$ in year $t$, $\alpha_i$ is a worker fixed effect, $\rho_{f(i,t),o(i,t)}^{g}$ is the gender-specific fixed effect for the employer--occupation cell $(f,o)$ held by worker $i$ in year $t$, and $\varepsilon_{it}$ is an idiosyncratic error term.\footnote{%
Section~\ref{s:model} writes pay in annual units to match annual injury probabilities. Dividing full-time annual pay by 52 shifts every log wage by a constant and leaves all slopes and decomposition terms unchanged.}
The control vector $X_{it}$ contains year dummies together with quadratic and cubic terms in age centered at 50; following \cite{CardEtAl2018} and \cite{casarico2024firms}, we omit the linear age term to avoid collinearity with year and worker fixed effects.

Cell effects are identified by workers who move across employers or switch between blue- and white-collar jobs within an employer \citep{AbowdCreecyKramarz2002}.
To use all available mobility links, we estimate equation~\eqref{eq:AKMwage} on the full INPS career panel and retain the largest connected component separately by gender; variance components are then computed over the representative BdI sample.
These connected components cover 96.5 percent of male and 92.7 percent of female person-years in the BdI sample (96.0 percent overall).
Consistent estimation requires conditional exogenous mobility, so that idiosyncratic wage shocks do not drive job transitions.
Earlier studies on Italian linked employer--employee data find that this assumption holds well \citep{macis2016exports,devicienti2019collective,casarico2024firms}.

\paragraph{Limited-mobility bias and split-sample corrections}
Even when mobility is exogenous, finite worker transitions per cell generate estimation error in $\hat\alpha_i$ and $\hat\rho_{fo}^g$ that is negatively correlated across the two sets of fixed effects \citep{andrews2008high,KlineSaggioSolvsten2020}.
Plug-in variance decompositions therefore overstate worker and cell variances and understate worker--cell sorting.
Following \cite{PalladinoBabetGodechotAKM}, we correct this bias using two sample splits built on the same connected panel.
In the \emph{whole-worker split}, each worker's entire career is assigned to one of two disjoint halves (stratified by main employer, gender, and mover status), and the AKM model is estimated separately in each half.
Since estimation errors are independent across halves, the covariance between the two half-sample cell effects gives an unbiased estimate of $\operatorname{Var}(\rho_{fo}^g)$, and pairing a worker's own-half effect with the cell effect from the opposite half gives an unbiased estimate of $\operatorname{Cov}(\alpha_i,\rho_{fo}^g)$.
No worker appears in both halves, however, so this design cannot correct $\operatorname{Var}(\alpha_i)$.
In the \emph{within-worker split}, we cut each multi-year career at a random year into an earlier and a later spell and assign one spell to each half.
Every split worker is then estimated on both sides, so cross-half covariances correct all three variance components on the subsample of multi-year careers.

\paragraph{Normalization}
Cell wage effects are identified only up to a gender-specific additive constant, so comparing $\hat\rho_{fo}^M$ and $\hat\rho_{fo}^F$ inside the same cell requires a reference sector.
Following \cite{CardCardosoKline2016} and \cite{casarico2024firms}, we normalize both male and female cell effects (and their split-sample counterparts) to have a zero mean in hospitality (NACE divisions 55--56, accommodation and food service), weighted by person-years, since hospitality is a low-surplus sector with minimal scope for rent sharing.
Firm productivity $z_f$ uses the same benchmark: in each firm-year with positive value added, we take excess log value added per worker above the hospitality mean, truncate negative values at zero, and average over the firm's observed years.
In the decomposition~\eqref{eq:KOB_full}, changing the wage normalization shifts the pay-schedule total $\mathcal P$ and its combined fixed-effect term one-for-one (and hence shifts every share of the gap).
Re-centering $z_f$ or $h_{fo}$ on a different reference sector leaves the total $\mathcal P$ unchanged and alters only how $\mathcal P$ splits between the combined fixed-effect term and the productivity or injury term.
All regression slopes, the allocation total $\mathcal A$, and every term inside $\mathcal A$ remain invariant to normalization because the employment share differences $\omega_{fo}^M - \omega_{fo}^F$ sum to zero.

\subsection{AKM injury model and validation}

To measure workplace safety net of worker composition, we estimate the corresponding two-way fixed effects model for annual injury probability:
\begin{equation}
\label{eq:AKMinjury}
I_{it} = \theta_i + h_{f(i,t),o(i,t)} + X_{it}'\eta + \nu_{it},
\end{equation}
where $I_{it}$ equals one if worker $i$ experiences a recorded workplace injury in year $t$, $\theta_i$ is a worker fixed effect, $h_{f(i,t),o(i,t)}$ is the pooled employer--occupation cell injury effect, $X_{it}$ contains the same age and year controls as in~\eqref{eq:AKMwage}, and $\nu_{it}$ is the error term.
We pool men and women when estimating~\eqref{eq:AKMinjury} so that $\hat h_{fo}$ captures the cell's overall safety record in annual probability units (Section~\ref{ss:cells}).
We center $\hat h_{fo}$ and its split-sample estimates to have zero mean in financial services (NACE division 64), a large sector with very low injury rates, and apply the same whole-worker and within-worker splits as for wages to correct the injury variance decomposition for limited-mobility bias.\footnote{%
We also estimate equation~\eqref{eq:AKMinjury} separately by gender for the variance decomposition in Table~\ref{tab:akm_injury_variance}, where variances and covariances are invariant to the gender-specific additive constant. In the cell pay regressions and decomposition, we use the pooled estimate $\hat h_{fo}$ so that men and women share a common cell-level risk regressor (as with productivity $z_f$) without an additional cross-gender normalization, and to preserve precision for a rare binary outcome in hazardous cells with few women.}

\paragraph{Validity of the injury AKM specification}
Because two-way fixed effects models have been tested far less often for workplace accidents than for wages, we check exogenous mobility and additivity at the employer level.
Adapting the mover event study of \cite{card2013workplace} to annual injury probabilities (Appendix Figure~\ref{fig:mobility}), we group employers into quartiles of leave-out coworker injury rates and track isolated job changers from $t=-2$ to $t=1$.
Pre-move injury rates are flat (workers leaving risky firms show no prior injury spike), while transitions across quartiles shift injury rates sharply up or down and same-quartile moves leave them flat.
Once same-quartile moves are netted out, five of the six opposite-move quartile pairs lie along the $-45^\circ$ symmetry line (Panel D), pointing against large match-specific effects.
Across all 100 pairs of worker- and firm-effect deciles (Appendix Figure~\ref{fig:residuals_distr}), mean residuals lie within $\pm 0.03$ (3 percentage points) in 84 pairs, with larger deviations mainly in the extreme firm deciles.\footnote{%
These patterns mirror the symmetric mover transitions and rare-binary Monte Carlo validation of bias-corrected injury AKM models in \cite{BiroEtAl2026}.}

\subsection{Cell regressions, collective agreements, and split-sample 2SLS}\label{ss:cell_empirics}

\paragraph{Estimation sample and pay-setting units}
Comparing men's and women's pay inside the same employer and broad occupation requires the dual-gender cells $\mathcal C$ of Section~\ref{ss:cells}.
Of the 102,241 cells in the BdI dual-connected sample (Section~\ref{s:data}), 45,850 have non-missing Cerved value added, whole-worker split estimates in both halves, and a recorded collective agreement; these form our estimation sample.

We estimate equation~\eqref{eq:psi_linear_cell} using each cell's modal national collective bargaining agreement (CCNL) as the pay-setting unit $k(f,o)$ (on average, the modal contract covers 90.1 percent of a cell's person-years).
Because a single agreement such as the metalworking contract covers several two-digit industries while a given industry uses multiple agreements, contract fixed effects hold contractual wage floors and bargaining institutions fixed without throwing away cross-industry variation in risk.
A shipyard and an electronics plant under the metalworking contract share bargaining institutions, so higher pay at the riskier plant cannot come from the contract itself; preserving this cross-industry margin requires replacing industry fixed effects with contract fixed effects rather than including both.
In our 45,850 cells, this cross-industry margin is substantial.
Across the 228 collective agreements in the sample, the average agreement spans 6.5 two-digit industries (3.1 effective industries when weighted by person-years), and holding the agreement fixed preserves 74 percent of the cross-industry standard deviation in injury risk.\footnote{Effective industries are measured by the inverse Herfindahl--Hirschman index ($1/\mathrm{HHI}$) of two-digit industry employment shares within each contract; retained cross-industry risk dispersion is $\operatorname{sd}(\bar h_{kc}-\bar h_k)/\operatorname{sd}(\bar h_c) = 0.74$, where $\bar h_c$ is the industry mean of cell injury risk.}
Section~\ref{s:additional} verifies that replacing contract fixed effects with two-digit industry fixed effects leaves our main conclusions unchanged.

\paragraph{Symmetric split-sample 2SLS and direct gender tests}
Because $\hat h_{fo}$ is an estimated AKM fixed effect, finite-sample estimation error attenuates OLS estimates of $\delta_g$ toward zero and can induce mechanical correlation with estimation error in $\hat\rho_{fo}^g$.
Our whole-worker split corrects both biases.
The two halves contain disjoint sets of workers, so estimation errors in the half-sample estimates $\hat h_{fo}^{(1)}$ and $\hat h_{fo}^{(2)}$ (as well as between $\hat\rho_{fo}^{g,(1)}$ and $\hat h_{fo}^{(2)}$) are independent.
We stack both directions into a symmetric 2SLS regression that treats the two halves equally: half 1 regresses $\hat\rho_{fo}^{g,(1)}$ on $\hat h_{fo}^{(1)}$ instrumented by $\hat h_{fo}^{(2)}$, and half 2 reverses their roles, with a half indicator alongside occupation, contract, and productivity controls.
All regressions run on the same 45,850 cells weighted by pooled person-years $N_{fo}$, with standard errors clustered at the employer level (which accounts for both the stacked halves and the blue- and white-collar groups inside each firm).

Since men and women share the same estimation sample, weights, and split-sample instruments, regressing the within-cell pay gap $\hat\rho_{fo}^M - \hat\rho_{fo}^F$ directly on the same regressors recovers $\gamma_M - \gamma_F$ and $\delta_M - \delta_F$ with standard errors that account for the within-firm covariance between male and female wage effects.
Finally, we plug the estimated fixed effects and slopes into equations~\eqref{eq:KOB_full}--\eqref{eq:unit_total} to decompose the employer--occupation pay gap into its pay-schedule and allocation components.

\section{Results}\label{s:results}

\subsection{Variance decomposition of wages and workplace injuries}

\paragraph{Wages}
Table~\ref{tab:akm_wage_variance} reports the variance decomposition of the AKM wage model~\eqref{eq:AKMwage} for all workers and separately by gender.
In the BdI sample, the variance of log weekly earnings is 0.1920 for men and 0.1775 for women (0.1971 pooled).
Worker fixed effects account for the largest share of dispersion: in the within-worker split (Panel C), they explain 39.4 percent of wage variance for men and 31.3 percent for women, somewhat below the plug-in figures of 41.2 and 36.4 percent in Panel A.

\begin{table}[!htb]
\caption{Variance decomposition of AKM wage effects}
\begin{tabular*}{\textwidth}{@{\extracolsep{\fill}}p{6.2cm}ccc@{}}
\toprule
& All & Men & Women \\
& (1) & (2) & (3) \\
\midrule
\multicolumn{4}{@{}l}{\textit{A. Plug-in estimates}} \\
Var(worker effects) & 0.0806 & 0.0791 & 0.0646 \\
 & {\footnotesize (40.88\%)} & {\footnotesize (41.22\%)} & {\footnotesize (36.41\%)} \\
Var(cell effects) & 0.0374 & 0.0373 & 0.0411 \\
 & {\footnotesize (18.97\%)} & {\footnotesize (19.43\%)} & {\footnotesize (23.16\%)} \\
Cov(worker, cell) & 0.0157 & 0.0153 & 0.0103 \\
 & {\footnotesize (7.95\%)} & {\footnotesize (8.00\%)} & {\footnotesize (5.79\%)} \\
\midrule
\multicolumn{4}{@{}l}{\textit{B. Whole-worker split}} \\
Var(cell effects) & 0.0351 & 0.0345 & 0.0368 \\
 & {\footnotesize (17.80\%)} & {\footnotesize (17.98\%)} & {\footnotesize (20.74\%)} \\
Cov(worker, cell) & 0.0172 & 0.0173 & 0.0133 \\
 & {\footnotesize (8.73\%)} & {\footnotesize (9.01\%)} & {\footnotesize (7.51\%)} \\
\midrule
\multicolumn{4}{@{}l}{\textit{C. Within-worker split}} \\
Var(worker effects) & 0.0715 & 0.0709 & 0.0514 \\
 & {\footnotesize (38.80\%)} & {\footnotesize (39.43\%)} & {\footnotesize (31.31\%)} \\
Var(cell effects) & 0.0297 & 0.0292 & 0.0314 \\
 & {\footnotesize (16.14\%)} & {\footnotesize (16.24\%)} & {\footnotesize (19.10\%)} \\
Cov(worker, cell) & 0.0162 & 0.0163 & 0.0128 \\
 & {\footnotesize (8.78\%)} & {\footnotesize (9.05\%)} & {\footnotesize (7.80\%)} \\
\midrule
Var(log weekly earnings) & 0.1971 & 0.1920 & 0.1775 \\
Var(log weekly earnings), split & 0.1842 & 0.1797 & 0.1641 \\
\addlinespace[.1cm]
Person-years & 52,115,118 & 33,486,114 & 18,129,703 \\
Cells & 142,565 & 112,000 & 80,790 \\
Person-years (within-worker split) & 38,814,058 & 25,365,817 & 13,209,806 \\
Cells (within-worker split) & 127,769 & 99,359 & 66,102 \\
\bottomrule
\end{tabular*}

\par
\note[Note]{
The table reports the variance decomposition of the AKM wage model in equation~\eqref{eq:AKMwage}, estimated with worker and employer--occupation cell effects on the full INPS sample and reported over the BdI sample, pooled and by gender.
Panel A reports plug-in estimates.
Panels B and C report split-sample estimates that correct for limited-mobility bias.
The whole-worker split assigns each worker to one half only, so it corrects cell variance and sorting covariance without identifying worker-effect variance.
The within-worker split cuts each multi-year career in two so every split worker is estimated in both halves and all three components are corrected on the subsample of multi-year careers (rows marked \emph{split} in the lower block).
Levels are in squared log units; figures in parentheses are percentages of the outcome variance in the same column and sample (twice the covariance enters the full variance identity).}
\label{tab:akm_wage_variance}
\end{table}

Employer--occupation cells account for roughly one fifth of wage variance for both genders.
In the whole-worker split (Panel B), cell effects explain 18.0 percent of wage variance for men and 20.7 percent for women (16.2 and 19.1 percent in Panel C).
Worker--cell sorting is strongly positive, and limited-mobility bias is larger in the smaller female sample.
Bias correction raises $\operatorname{Cov}(\alpha_i, \rho_{fo}^g)$ from 8.0 to 9.0 percent of wage variance for men and from 5.8 to 7.5 percent for women in Panel B; since twice the covariance enters total variance, sorting accounts for 18.0 and 15.0 percent (implying correlations of 0.36 for men and 0.32 for women in Panel C).
Cell effects and twice the sorting covariance together account for about 36 percent of wage variance for both men and women.
This combined share exceeds pure firm-level estimates for Italy \citep{casarico2024firms,PalladinoEtAl2025}, as expected once blue- and white-collar pay differences enter the employer--occupation effect, and confirms that employer--occupation pay is a major margin of earnings inequality for both genders.

\paragraph{Workplace injuries}
Table~\ref{tab:akm_injury_variance} reports the corresponding decomposition for annual injury probability~\eqref{eq:AKMinjury}.

\begin{table}[!htb]
\caption{Variance decomposition of AKM injury effects}
\begin{tabular*}{\textwidth}{@{\extracolsep{\fill}}p{6.2cm}ccc@{}}
\toprule
& All & Men & Women \\
& (1) & (2) & (3) \\
\midrule
\multicolumn{4}{@{}l}{\textit{A. Plug-in estimates}} \\
Var(worker effects) & 0.0037 & 0.0043 & 0.0029 \\
 & {\footnotesize (15.93\%)} & {\footnotesize (16.40\%)} & {\footnotesize (16.14\%)} \\
Var(cell effects) & 0.0007 & 0.0010 & 0.0004 \\
 & {\footnotesize (2.86\%)} & {\footnotesize (3.69\%)} & {\footnotesize (2.28\%)} \\
Cov(worker, cell) & $-$0.0002 & $-$0.0004 & $-$0.0002 \\
 & {\footnotesize (-0.97\%)} & {\footnotesize (-1.47\%)} & {\footnotesize (-0.97\%)} \\
\midrule
\multicolumn{4}{@{}l}{\textit{B. Whole-worker split}} \\
Var(cell effects) & 0.0004 & 0.0005 & 0.0002 \\
 & {\footnotesize (1.61\%)} & {\footnotesize (1.96\%)} & {\footnotesize (0.86\%)} \\
Cov(worker, cell) & 0.0000 & $-$0.0000 & 0.0000 \\
 & {\footnotesize (0.06\%)} & {\footnotesize (-0.03\%)} & {\footnotesize (0.20\%)} \\
\midrule
\multicolumn{4}{@{}l}{\textit{C. Within-worker split}} \\
Var(worker effects) & 0.0011 & 0.0012 & 0.0008 \\
 & {\footnotesize (4.58\%)} & {\footnotesize (4.61\%)} & {\footnotesize (4.41\%)} \\
Var(cell effects) & 0.0004 & 0.0005 & 0.0001 \\
 & {\footnotesize (1.50\%)} & {\footnotesize (1.82\%)} & {\footnotesize (0.77\%)} \\
Cov(worker, cell) & 0.0000 & 0.0000 & 0.0000 \\
 & {\footnotesize (0.09\%)} & {\footnotesize (0.02\%)} & {\footnotesize (0.21\%)} \\
\midrule
Var(injury probability) & 0.0231 & 0.0260 & 0.0180 \\
Var(injury probability), split & 0.0239 & 0.0266 & 0.0190 \\
\addlinespace[.1cm]
Person-years & 52,115,118 & 33,486,114 & 18,129,703 \\
Cells & 142,565 & 112,000 & 80,790 \\
Person-years (within-worker split) & 38,814,058 & 25,365,817 & 13,209,806 \\
Cells (within-worker split) & 127,769 & 99,359 & 66,102 \\
\bottomrule
\end{tabular*}

\par
\note[Note]{
The table reports the variance decomposition of the AKM injury model in equation~\eqref{eq:AKMinjury}, estimated with worker and employer--occupation cell effects on the full INPS sample and reported over the BdI sample, pooled and by gender.
Panel A reports plug-in estimates.
Panels B and C report split-sample estimates that correct for limited-mobility bias.
The whole-worker split assigns each worker to one half only, so it corrects cell variance and sorting covariance without identifying worker-effect variance.
The within-worker split cuts each multi-year career in two so every split worker is estimated in both halves and all three components are corrected on the subsample of multi-year careers (rows marked \emph{split} in the lower block).
Levels are in squared probability units; figures in parentheses are percentages of the outcome variance in the same column and sample (twice the covariance enters the full variance identity).}
\label{tab:akm_injury_variance}
\end{table}

Because a week-long workplace accident is an infrequent binary event ($\operatorname{Var} = 0.0231$ overall, 0.0260 for men, and 0.0180 for women), idiosyncratic realizations account for most of the variance.
Even so, persistent worker and workplace components remain once limited-mobility bias is removed, and for a rare binary outcome the bias correction is large.

In the plug-in estimates (Panel A), worker effects appear to explain about 16 percent of injury variance, cell effects explain 2.9 percent overall (3.7 percent for men and 2.3 percent for women), and the worker--cell covariance is negative ($-$1.0 percent).
After split-sample correction, the worker share falls to 4.6 percent in the within-worker split (Panel C), nearly identical for men (4.6 percent) and women (4.4 percent).
Cell effects account for 1.6 percent of overall variance in the whole-worker split (Panel B), but are more than twice as large for men (2.0 percent) as for women (0.9 percent; 1.5, 1.8, and 0.8 percent in Panel C).
Individual heterogeneity in accident risk is virtually the same for men and women, but men work across a much wider range of workplace hazards while women are concentrated in safer workplaces.
Unlike wages, injuries show zero worker--cell sorting once limited-mobility bias is removed: the negative plug-in covariance disappears (0.06 percent overall, $-$0.03 percent for men, and 0.20 percent for women in Panel B; Appendix Figure~\ref{fig:joint_distr} shows the employer-level plug-in distribution).
More injury-prone workers neither cluster in hazardous workplaces nor avoid them.

Although 1.6 percent is modest as a share of the variance of a rare binary outcome, it corresponds to a cross-cell standard deviation of 1.93 percentage points in annual injury risk (wide dispersion relative to a 2 percent average injury rate).
Comparing the bias-corrected and plug-in variances in Table~\ref{tab:akm_injury_variance} shows that 56 percent of the raw variance in estimated cell injury effects is signal and roughly 44 percent is finite-sample noise, which predicts sizable OLS attenuation and motivates our split-sample 2SLS estimator.

\subsection{Employer--occupation pay regressions}\label{ss:slopes}

Table~\ref{tab:fo_slopes} reports estimates of equation~\eqref{eq:psi_linear_cell}, regressing male and female employer--occupation wage effects on excess log value added per worker and pooled injury risk across the 45,850 dual-gender cells with occupation and collective-agreement fixed effects.
Appendix Figure~\ref{fig:FE_corr} (Panels A and B) plots the corresponding binned scatter relationships.

\begin{table}[!htb]
\caption{Employer--occupation pay regressions}
\begin{tabular*}{\textwidth}{@{\extracolsep{\fill}}p{5.6cm}cccc@{}}
\toprule
& \multicolumn{2}{c}{\textbf{OLS}} & \multicolumn{2}{c}{\textbf{2SLS}} \\
\cmidrule(lr){2-3} \cmidrule(lr){4-5}
& Men & Women & Men & Women \\
& (1) & (2) & (3) & (4) \\
\midrule
\multicolumn{5}{@{}l}{\textit{A. Slopes by gender}} \\
Productivity, \(\gamma_g\) & 0.1017 & 0.0894 & 0.0997 & 0.0866 \\
& (0.0061) & (0.0065) & (0.0060) & (0.0064) \\
Injury risk, \(\delta_g\) & 0.8521 & 0.7860 & 1.1585 & 1.0853 \\
& (0.1211) & (0.1875) & (0.1812) & (0.2388) \\
First-stage \(F\) & --- & --- & 201.8 & 201.8 \\
\midrule
\multicolumn{5}{@{}l}{\textit{B. Gender differences and ratios}} \\
\(\gamma_M-\gamma_F\), direct & \multicolumn{2}{c}{0.0123} & \multicolumn{2}{c}{0.0130} \\
& \multicolumn{2}{c}{(0.0027)} & \multicolumn{2}{c}{(0.0027)} \\
\(\delta_M-\delta_F\), direct & \multicolumn{2}{c}{0.0661} & \multicolumn{2}{c}{0.0732} \\
& \multicolumn{2}{c}{(0.1418)} & \multicolumn{2}{c}{(0.1871)} \\
\addlinespace[.2cm]
\(\gamma_F/\gamma_M\) & \multicolumn{2}{c}{0.879} & \multicolumn{2}{c}{0.869} \\
\(\delta_F/\delta_M\) & \multicolumn{2}{c}{0.922} & \multicolumn{2}{c}{0.937} \\
\midrule
\multicolumn{5}{@{}l}{\textit{C. Injury slope by margin}} \\
Across industries within contract & 1.3986 & 1.6304 & 1.4000 & 1.6219 \\
& (0.2719) & (0.4183) & (0.3532) & (0.4579) \\
Within contract and industry & 0.7444 & 0.6196 & 1.0879 & 0.9280 \\
& (0.1166) & (0.1589) & (0.1733) & (0.2202) \\
\(p\)-value, equal slopes & 0.0083 & 0.0087 & 0.3250 & 0.0997 \\
\addlinespace[.2cm]
Observations & \multicolumn{2}{c}{45,850} & \multicolumn{2}{c}{45,850} \\
\bottomrule
\end{tabular*}

\par
\note[Note]{
The table reports regressions of gender-specific employer--occupation wage effects on excess log value added per worker and the pooled employer--occupation injury effect, with occupation and collective-agreement (CCNL) fixed effects as in equation~\eqref{eq:psi_linear_cell}.
Wage effects and excess log value added per worker (truncated below at zero) are normalized relative to hospitality (NACE divisions 55--56); cell injury effects are centered on financial services (NACE division 64).
Each cell is assigned its modal collective agreement.
The estimation sample consists of the 45,850 dual-gender cells in the dual-connected sample with non-missing Cerved balance-sheet data, whole-worker split estimates, and a recorded collective agreement; regressions are weighted by pooled cell person-years.
In columns 3 and 4, the injury effect is instrumented with its split-sample counterpart via symmetric stacked 2SLS.
The ``direct'' rows in Panel B estimate the same slopes on the within-cell pay gap $\hat\rho_{fo}^M - \hat\rho_{fo}^F$ so that standard errors account for the covariance between male and female cell effects.
The gender ratios are point estimates.
Panel C reports separate injury slopes across industries within a contract and within a contract and industry. Its $p$-value tests equality of the two slopes for each gender.
The slopes in Panel A enter the decomposition in Table~\ref{tab:fo_decomposition}.
Standard errors clustered at the employer level are in parentheses.}
\label{tab:fo_slopes}
\end{table}

Even with universal public injury insurance (INAIL) and national collective agreements, uncompensated injury harm and employer safety costs remain large enough to generate a clear compensating differential above contractual pay floors.
In OLS (columns 1 and 2), a one percentage point increase in a cell's annual injury probability raises pay by 0.85 percent for men ($\hat\delta_M = 0.852$, s.e.\ 0.121) and 0.79 percent for women ($\hat\delta_F = 0.786$, s.e.\ 0.188).
Finite-sample noise in $\hat h_{fo}$ hides more than a quarter of the true risk premium: instrumenting injury risk with its split-sample counterpart (columns 3 and 4, first-stage $F = 201.8$) raises both slopes by 36 to 38 percent, to 1.16 percent for men ($\hat\delta_M = 1.159$, s.e.\ 0.181) and 1.09 percent for women ($\hat\delta_F = 1.085$, s.e.\ 0.239).
A one-standard-deviation rise in true cell risk (1.93 percentage points) lifts pay by 2.2 percent for men and 2.1 percent for women, comparable to a 20 to 25 log-point increase in employer value added per worker (given the productivity slopes in Panel A).
Evaluated at dual-connected average annual earnings, a one percentage point rise in risk translates into roughly 360 euros per year for men and 220 euros for women (a euro gap we examine in Section~\ref{sec:welfare}).

Panel B tests the gender difference directly by regressing the within-cell pay gap $\hat\rho_{fo}^M - \hat\rho_{fo}^F$ on the same covariates.
Women receive 92.2 percent of men's risk slope in OLS and 93.7 percent in 2SLS.
The direct difference $\hat\delta_M - \hat\delta_F$ is 0.066 (s.e.\ 0.142, $p = 0.64$) under OLS and 0.073 (s.e.\ 0.187, $p = 0.70$) under 2SLS, small in magnitude and not statistically significant.
Consistent with \cite{lavetti2023gender} for fatal risk in Brazil, Italian employers reward non-fatal workplace risk similarly for men and women in percentage terms.

The pattern for employer productivity is different.
In 2SLS, a 10 log-point increase in excess value added per worker raises men's pay by about 1.00 log point ($\hat\gamma_M = 0.0997$, s.e.\ 0.0060) and women's by 0.87 log points ($\hat\gamma_F = 0.0866$, s.e.\ 0.0064).
Women receive 86.9 percent of men's productivity pass-through (87.9 percent in OLS), and the direct difference $\hat\gamma_M - \hat\gamma_F = 0.0130$ (s.e.\ 0.0027, $t = 4.76$) is highly statistically significant, in line with cross-country rent-sharing evidence \citep{CardCardosoKline2016,PalladinoEtAl2025} and recent findings on individual wage bargaining \citep{caldwell2026bargaining}.
Proposition~\ref{prop:log_akm} explains why the two slopes diverge across genders.
In~\eqref{eq:log_slope}, productivity pass-through ($\beta_g Y'/R_{fj}^g$) scales directly with worker bargaining power $\beta_g$, so women's lower slope points to weaker bargaining power even though their lower baseline pay $R_{fj}^g$ enters the denominator.
In the risk slope ($[-\beta_g C' + (1-\beta_g)V_g']/R_{fj}^g$), however, weaker bargaining power reduces only the shared safety-cost term while raising the weight $1-\beta_g$ on direct injury compensation; for a given marginal injury cost $V_g'$, lower baseline earnings also lift women's percentage slope toward men's (and higher female injury disutility would raise it further).

\paragraph{Between-industry and within-industry risk margins}
A natural concern with replacing industry fixed effects with collective-agreement fixed effects is that $\hat\delta_g$ could be driven by unobserved pay differences across industries under the same contract rather than risk pricing across employers in the same industry.
To test this, Panel C of Table~\ref{tab:fo_slopes} enters cross-industry risk within a contract ($\bar h_{kc} - \bar h_k$) and within-industry risk ($h_{fo} - \bar h_{kc}$) separately.
In OLS, cross-industry risk looks much steeper than within-industry risk (1.40 against 0.74 for men; 1.63 against 0.62 for women; $p < 0.01$).
Once both terms are instrumented with their split-sample counterparts, however, the noisier within-industry slope jumps to 1.09 (s.e.\ 0.17) for men and 0.93 (s.e.\ 0.22) for women, while the cross-industry slope barely moves (1.40, s.e.\ 0.35, and 1.62, s.e.\ 0.46).
Equality of the two margins is no longer rejected ($p = 0.33$ for men, $p = 0.10$ for women).
Two employers in the same two-digit industry and under the same collective agreement still pay roughly 1 percent more per percentage point of injury risk; compensating differentials therefore operate at the workplace level, not just across broad sectors.

\subsection{Decomposing the gender gap in employer--occupation pay}

Table~\ref{tab:fo_decomposition} combines these slopes with male and female employment shares in the Kitagawa--Oaxaca--Blinder decomposition of equation~\eqref{eq:KOB_full}, using national collective agreements as the pay-setting unit.
Across the 45,850 dual-gender cells in $\mathcal C$, the gender gap in employer--occupation pay is 7.80 log points, or 32.8 percent of the 23.8 log-point weekly wage gap in the dual-connected sample.

\begin{table}[!htb]
\caption{Decomposition of the gender gap in employer--occupation pay}
\begin{tabular*}{\textwidth}{@{\extracolsep{\fill}}p{6.7cm}cccc@{}}
\toprule
& \multicolumn{2}{c}{\textbf{OLS}} & \multicolumn{2}{c}{\textbf{2SLS}} \\
\cmidrule(lr){2-3} \cmidrule(lr){4-5}
& Level & \textit{Share} & Level & \textit{Share} \\
& (1) & (2) & (3) & (4) \\
\midrule
\multicolumn{5}{@{}l}{\textit{A. Pay schedule}} \\
\quad Occupation + contract (combined) & 0.0156 & \textit{20.0} & 0.0148 & \textit{19.0} \\
\quad Productivity & 0.0129 & \textit{16.5} & 0.0137 & \textit{17.5} \\
\quad Injury risk & 0.0005 & \textit{0.6} & 0.0005 & \textit{0.7} \\
\quad Remainder & $-$0.0012 & \textit{$-$1.6} & $-$0.0012 & \textit{$-$1.6} \\
\textbf{Pay schedule} & \textbf{0.0278} & \textbf{\textit{35.6}} & \textbf{0.0278} & \textbf{\textit{35.6}} \\
\midrule
\multicolumn{5}{@{}l}{\textit{B. Allocation}} \\
\quad Occupation & $-$0.0115 & \textit{$-$14.7} & $-$0.0118 & \textit{$-$15.1} \\
\quad Contract (institutions) & 0.0273 & \textit{35.0} & 0.0274 & \textit{35.1} \\
\quad Productivity & 0.0239 & \textit{30.7} & 0.0232 & \textit{29.7} \\
\qquad between contracts & 0.0196 & \textit{25.1} & 0.0190 & \textit{24.3} \\
\qquad between industries, within contract & 0.0010 & \textit{1.3} & 0.0010 & \textit{1.3} \\
\qquad within contract--industry & 0.0033 & \textit{4.3} & 0.0032 & \textit{4.2} \\
\quad Injury risk & 0.0024 & \textit{3.1} & 0.0034 & \textit{4.3} \\
\qquad between contracts & 0.0013 & \textit{1.7} & 0.0018 & \textit{2.3} \\
\qquad between industries, within contract & 0.0002 & \textit{0.2} & 0.0002 & \textit{0.3} \\
\qquad within contract--industry & 0.0010 & \textit{1.2} & 0.0013 & \textit{1.7} \\
\quad Remainder & 0.0080 & \textit{10.2} & 0.0080 & \textit{10.3} \\
\textbf{Allocation} & \textbf{0.0502} & \textbf{\textit{64.4}} & \textbf{0.0502} & \textbf{\textit{64.4}} \\
\midrule
\textbf{Gap on \(\mathcal{C}\)} & \textbf{0.0780} & \textbf{\textit{100.0}} & \textbf{0.0780} & \textbf{\textit{100.0}} \\
\addlinespace[.3cm]
Sorting across contracts, total & 0.0482 & \textit{61.8} & 0.0482 & \textit{61.8} \\
\bottomrule
\end{tabular*}

\par
\note[Note]{
The table reports the Kitagawa--Oaxaca--Blinder decomposition of equation~\eqref{eq:KOB_full} across the 45,850 dual-gender cells $\mathcal C$, with national collective agreements (CCNL) as the pay-setting unit.
``Level'' is in log units (multiply by 100 for log points); ``Share'' is the percentage of the 7.80 log-point gender gap in employer--occupation pay on $\mathcal C$.
In the pay-schedule block, occupation and contract fixed effects appear as one combined row because only their sum is identified.
In the allocation block, productivity and injury risk are split into sorting between contracts, between industries within a contract, and across employers and occupations within a contract and industry (equation~\ref{eq:allocation_split}).
The bottom row, ``Sorting across contracts, total,'' equals $\mathcal A_{\mathrm{unit}}$ in equation~\eqref{eq:unit_total}: the contract row plus the between-contract productivity and injury rows.
Columns 3 and 4 use the symmetric split-sample 2SLS slopes from Panel A of Table~\ref{tab:fo_slopes}. Shares may not sum exactly due to rounding.}
\label{tab:fo_decomposition}
\end{table}

\paragraph{Allocation versus pay schedules}
Allocation accounts for 64.4 percent of the gap (5.02 log points) and the pay schedule for 35.6 percent (2.78 log points).
Nearly two thirds of the employer--occupation pay gap therefore reflects where men and women work, so equal-pay enforcement strictly within the same employer and broad occupation would leave most of the workplace gap untouched (recall that $\mathcal A$ in log points is invariant to normalization and to the regression specification, whereas $\mathcal P$ and every percentage share depend on the normalization).

Inside the same cell (Panel A), women's lower pass-through of employer productivity adds 1.3 to 1.4 log points (16.5 to 17.5 percent of the gap), or roughly half of the entire pay-schedule block.
The combined occupation and contract fixed effects add another 1.5 to 1.6 log points (19.0 to 20.0 percent), which includes baseline within-cell differences and any finer task sorting inside broad occupations~\eqref{eq:cell_gap}.
Unequal pricing of injury risk contributes just 0.05 log points (0.6 to 0.7 percent), based on a slope difference that is statistically indistinguishable from zero.

\paragraph{Sorting across collective agreements}
In Panel B, sorting across collective agreements is by far the largest force.
It enters through three rows: the institutional pay level of the contract (35.0 to 35.1 percent), between-contract productivity sorting (24.3 to 25.1 percent), and between-contract injury sorting (1.7 to 2.3 percent).
Their sum, reported in the bottom row ($\mathcal A_{\mathrm{unit}}$ in equation~\ref{eq:unit_total}), is 4.82 log points, or 61.8 percent of the employer--occupation pay gap under both OLS and 2SLS.
Men and women work under very different collective agreements (for example, metalworking and heavy industry versus retail and services), and sorting into higher-paying contracts alone accounts for just over three fifths of the gap.
How this 61.8 percent divides among institutional pay floors, productivity, and risk rests on extrapolation, because $\gamma_g$ and $\delta_g$ are estimated within contracts and applied across them.
Section~\ref{s:additional} illustrates this directly: replacing collective agreements with two-digit industries leaves the combined sorting total almost unchanged (65.4 percent) while shifting its internal breakdown, though not the total contribution of injury risk.

Other allocation margins are much smaller or work in women's favor.
Occupational sorting reduces the gap by 1.15 to 1.18 log points ($-$14.7 to $-$15.1 percent), because women hold higher-paying white-collar jobs more often than men, offsetting less than a quarter of cross-contract sorting.
Sorting into more productive employers within the same contract and industry adds 4.2 to 4.3 percent (0.32 to 0.33 log points), and sorting into more productive industries within the same contract adds 1.3 percent (0.10 log points).
The allocation remainder adds 10.2 to 10.3 percent (0.80 log points) and reflects men's higher presence in cells whose pay exceeds what occupation, contract, productivity, and risk predict.

\paragraph{The contribution of workplace injury risk}
Summing the pay-schedule and allocation injury rows shows that workplace injury risk explains 3.7 percent of the employer--occupation pay gap under OLS (0.29 log points) and 5.0 percent under 2SLS (0.39 log points).
Relative to the 23.8 log-point weekly wage gap, injury risk accounts for 1.2 to 1.6 percent of the overall gender wage gap, or roughly 60 to 80 euros per year for a woman (and 90 to 120 euros for a man) at dual-connected average earnings.
For a single observed job attribute, that is a meaningful share of the pay gap.

Nearly all of this contribution comes from allocation (3.1 percent in OLS and 4.3 percent in 2SLS).
More than half reflects men working under riskier collective agreements (1.7 to 2.3 percent, or 0.13 to 0.18 log points), while roughly 40 percent reflects men working at riskier employers and occupations within the same contract and industry (1.2 to 1.7 percent, or 0.10 to 0.13 log points), a workplace margin that industry-level risk proxies miss entirely.
Within the same collective agreement, men and women scarcely sort across industries of different risk at all: that row accounts for just 0.2 to 0.3 percent of the gap (0.02 log points).
That tiny share does not reflect a lack of within-contract risk variation (three quarters of cross-industry risk dispersion survives holding the contract fixed) or a zero price on cross-industry risk.
Even if we evaluate the two within-contract margins using their separate 2SLS slopes from Panel C of Table~\ref{tab:fo_slopes} (1.62 across industries and 0.93 within industries), the between-industry row rises only to 0.4 percent and total injury risk stays at 4.9 percent.\footnote{%
The between-contract injury row (1.7 to 2.3 percent) extrapolates the within-contract slope across contracts. Even if cross-contract risk carried the higher between-industry point estimate of 1.62 rather than 1.09, that row would rise by roughly one percentage point and total injury risk would remain below 7 percent.}

\paragraph{Cross-cell versus within-cell injury exposure}
Dividing the 2SLS injury allocation contribution (0.34 log points) by women's risk slope (1.09) shows why the injury channel is this size.
Across the dual-gender sample $\mathcal C$, men work in cells with a pooled annual injury probability 0.31 percentage points higher than women's (0.17 percentage points across contracts, 0.02 points across industries within a contract, and 0.12 points within a contract and industry).
This cross-cell gap is much narrower than the raw gender gap in annual injury rates, which stands at 1.07 percentage points across the full workforce (2.54 against 1.47 percent) and 0.67 percentage points inside the dual-connected sample (2.50 against 1.82 percent).
In a large manufacturer's blue-collar workforce, for instance, both men and women belong to the same employer--occupation cell, yet men more often operate heavy machinery, forklifts, or welding equipment while women more often staff assembly, inspection, or packing lines.
Our linked administrative records price safety differences \emph{between} broad employer--occupation cells; the rest of the gender gap in actual workplace injuries occurs \emph{inside} them, through specific tasks and worker-level differences that our cell-level risk measure does not capture.

Finally, by Proposition~\ref{prop:endogenous_sorting}, a positive wage--risk slope does not imply that the premium covers the full cost of injury, and the allocation gap in Table~\ref{tab:fo_decomposition} cannot by itself separate gender differences in injury disutility from differences in non-risk job fit or job offers (we return to welfare and policy implications in Section~\ref{sec:welfare}).

\FloatBarrier
\section{Alternative specifications and robustness}\label{s:additional}

\subsection{Industry fixed effects in place of collective agreements}\label{ss:industry_fe}

Appendix Table~\ref{tab:coefficients_industry} re-estimates the cell regressions on the same 45,850 cells after replacing the 228 collective-agreement dummies with two-digit NACE industry fixed effects; Appendix Figure~\ref{fig:FE_corr} (Panels C and D) plots the corresponding binned scatter relationships.
Because industry dummies absorb all variation in risk across industries, $\delta_g$ is identified solely from comparisons across employers and occupations within the same two-digit industry.

The risk slopes closely match the within-industry estimates in Panel C of Table~\ref{tab:fo_slopes} and sit slightly below the baseline estimates under collective-agreement fixed effects once cross-industry variation within contracts is removed.
Under 2SLS (first-stage $F = 580.0$), a one percentage point increase in annual injury probability raises cell pay by 1.03 percent for men ($\hat\delta_M = 1.026$, s.e.\ 0.150) and 0.85 percent for women ($\hat\delta_F = 0.852$, s.e.\ 0.199).
Women receive 83.0 percent of men's risk slope in 2SLS (80.6 percent in OLS), and the direct gender difference remains statistically insignificant ($\hat\delta_M - \hat\delta_F = 0.174$, s.e.\ 0.148, $p = 0.24$).
The productivity slopes are higher than under contract fixed effects, at 0.1267 for men and 0.1146 for women, because pay differences across collective agreements used by more productive firms within the same industry now load onto productivity; the female-to-male ratio is 0.905 (0.911 in OLS), and the direct gender difference ($\hat\gamma_M - \hat\gamma_F = 0.0121$, s.e.\ 0.0034, $t = 3.54$) remains highly statistically significant.

Appendix Table~\ref{tab:deco_industry} reports the corresponding decomposition.
The pay-schedule (35.6 percent, or 2.78 log points) and allocation (64.4 percent, or 5.02 log points) totals out of the 7.80 log-point gap are unchanged by construction.
Sorting across two-digit industries accounts for 65.4 percent of the gap (5.10 log points under both OLS and 2SLS), very close to the 61.8 percent found for sorting across collective agreements.
Whether workplaces are grouped by collective agreement or by two-digit industry, sorting across broad pay-setting units explains 62 to 65 percent of the employer--occupation pay gap.
Inside that total, however, the partition shifts: in 2SLS, industry pay levels account for 32.1 percent and between-industry productivity accounts for 31.5 percent, against 35.1 percent for contract pay levels and 24.3 percent for between-contract productivity in Table~\ref{tab:fo_decomposition}.
As Section~\ref{ss:accounting} shows, the data pin down this 62 to 65 percent sorting total cleanly, whereas its split among institutional floors, productivity, and risk depends on how within-unit slopes are extrapolated across units.
Even so, total workplace injury risk explains 3.7 percent of the gap in OLS and 5.0 percent in 2SLS (0.29 to 0.39 log points), the same share as under collective-agreement fixed effects to the first decimal place.
Replacing contracts with industries shifts a small part of that total from allocation (2.4 to 3.4 percent) into the pay schedule (1.4 to 1.6 percent), because the female-to-male risk ratio is slightly lower under industry fixed effects (0.83 against 0.94).

\subsection{Measuring productivity with net sales per worker}\label{ss:sales}

Value added per worker can be noisy for employers with lumpy intermediate purchases or accounting adjustments.
Appendix Table~\ref{tab:regressions_coefs_firm_level_sales} therefore replaces excess log value added per worker with excess log net sales per worker (also centered on hospitality) on the same 45,850 cells, both with collective-agreement fixed effects (Panel A) and with two-digit industry fixed effects (Panel B).

Because net sales per worker vary more widely across firms than value added per worker (reflecting differences in intermediate-input shares), $\hat\gamma_g$ scales down mechanically: in 2SLS, $\hat\gamma_M = 0.0628$ and $\hat\gamma_F = 0.0556$ with contract fixed effects, and 0.0688 against 0.0612 with industry fixed effects.
The gender ratios and tests of equality barely change.
Women receive 88.4 percent of men's sales slope under contract fixed effects ($t = 3.79$ on the direct difference) and 88.9 percent under industry fixed effects ($t = 3.60$).
For injury risk, 2SLS gives $\hat\delta_M = 0.982$ and $\hat\delta_F = 0.928$ under contract fixed effects (a ratio of 94.4 percent, direct difference 0.055, s.e.\ 0.191, $F = 205.9$).
Under industry fixed effects, the estimates are $\hat\delta_M = 1.053$ and $\hat\delta_F = 0.878$ (a ratio of 83.4 percent, direct difference 0.175, s.e.\ 0.148, $F = 578.6$).
Across all four combinations of fixed effects and productivity measures, cell risk carries a premium near 1 percent per percentage point of annual injury probability, while women receive 87 to 91 percent of men's productivity pass-through (statistically significant in every specification) and 83 to 94 percent of men's risk slope (never statistically different from parity).

\section{What is a workplace injury worth?}\label{sec:welfare}

\paragraph{Implied euro premiums}
Because cell risk is an annual injury probability, the risk slope $\delta_g$ has a direct reading: it is the pay premium per expected injury, measured in years of earnings.
From Panel A of Table~\ref{tab:fo_slopes}, the 2SLS estimates ($\hat\delta_M = 1.1585$ and $\hat\delta_F = 1.0853$) imply that employers pay men 1.16 years of earnings and women 1.09 years per expected injury lasting at least seven days (0.85 and 0.79 years under OLS), or roughly one year of pay for both genders.
Multiplying these 2SLS slopes by dual-connected mean annual earnings from Table~\ref{tab:descriptives} ($\bar W_M = 31{,}319$ euros for men and $\bar W_F = 19{,}993$ euros for women) yields an annual premium ($0.01\,\hat\delta_g \bar W_g$) of 363 euros per percentage point of risk for men and 217 euros for women.
Taking mean earnings across millions of person-years as fixed, the 95 percent confidence intervals are 252 to 474 euros for men and 123 to 311 euros for women.
Per expected injury ($\hat\delta_g \bar W_g$), that comes to 36,300 euros for men and 21,700 euros for women, so women's euro premium is 60 percent of men's, close to their earnings ratio of 64 percent.
These figures are in line with the classic range of non-fatal injury risk premiums reviewed by \cite{ViscusiAldy2003} (20,000 to 70,000 in 2000 US dollars across roughly forty studies), with women's premium near its lower end.
A premium of roughly a year of average earnings arises even though Italian workers already have mandatory INAIL insurance replacing 60 to 75 percent of lost wages.
Uncompensated physical pain, career disruption, and earnings losses above INAIL's replacement rate remain large enough to sustain sizable compensating pay above national collective-agreement floors.

The 146-euro gap per percentage point of risk (363 against 217 euros) is statistically different from zero (95 percent confidence interval: 57 to 235 euros, using the covariance implied by the direct-difference standard error in Panel B of Table~\ref{tab:fo_slopes}), yet very little of it reflects a flatter risk slope for women.
If women kept their mean earnings of 19,993 euros while receiving men's risk slope (1.1585 instead of 1.0853), their annual premium would rise from 217 to 232 euros, an insignificant gain of 15 euros (s.e.\ 37 euros).
Conversely, applying women's slope to men's earnings lowers men's premium by 23 euros (s.e.\ 59 euros), to 340 euros.
Lower baseline annual earnings (from both lower weekly wages and higher part-time incidence in Table~\ref{tab:descriptives}) thus account for 84 to 90 percent of the euro gap in risk pay, the denominator effect of Section~\ref{ss:pay}.

\paragraph{Welfare and policy interpretation}
These euro figures summarize equilibrium wage--risk slopes for injuries lasting at least seven days; they do not equal workers' willingness to pay for safety or the welfare gain from preventing an accident.
Multiplying the risk slope in equation~\eqref{eq:log_slope} by baseline pay gives the euro premium per expected injury, $\partial R_{fj}^g / \partial h_{fj} = V_g'(h_{fj}) - \beta_g\bigl[V_g'(h_{fj}) + C'(h_{fj})\bigr]$.
The wage premium equals marginal injury harm $V_g'$ only in two special cases: when worker bargaining power is zero ($\beta_g = 0$) or when the employer chooses risk to maximize match surplus ($-C' = V_g'$, Section~\ref{ss:pay}).
Outside those cases, the equilibrium slope mixes employer safety savings ($-\beta_g C'$) with partial compensation for worker harm ($(1-\beta_g)V_g'$).
In addition, unobserved job productivity, search frictions, and preference sorting can push hedonic wage slopes further from average willingness to pay \citep{hwang1998hedonic}.
For the same reason, women's smaller euro premium (21,700 against 36,300 euros) does not show that women value physical safety less than men: lower baseline earnings scale down any proportional risk premium, and differences in bargaining power $\beta_g$ also change how abatement costs and injury harm enter the wage.

Our findings also separate two policy debates that are often conflated.
First, policies aimed at narrowing the gender pay gap operate mainly through where men and women work and how firm rents are shared: physical injury risk accounts for 4 to 5 percent of the workplace pay gap, whereas sorting across collective agreements and industries accounts for over 60 percent and unequal productivity rent sharing drives half of within-cell pay differences.
Second, workplace safety policies (such as tighter inspections, safety mandates, or stronger experience rating in INAIL premiums) cannot be judged from equilibrium wage slopes alone.
Whenever risky jobs only partially compensate workers for injury harm (Proposition~\ref{prop:endogenous_sorting} and Figure~\ref{fig:model_risk_pay}, consistent with separation-rate evidence of undercompensation at high-risk firms in \citealt{BiroEtAl2026}), two conclusions follow.
Subtracting actual injury harm narrows the gender gap in workplace net payoffs by more than the 4 to 5 percent compensating share observed in cell wages (the two coincide only in the two special cases above).
Lowering workplace hazard can also reduce compensating wage premiums while still raising worker welfare through lower expected harm, so a wage drop after a safety mandate can mark a welfare gain for workers.

\section{Conclusion}\label{s:conclusion}

Italian employers pay a clear premium for physical danger, worth roughly one year of earnings per expected injury, with no significant gender difference in percentage terms.
Employer productivity shows a sharp contrast: inside the same firm and occupation, women capture a significantly smaller share of value-added rents than men.
Because men hold riskier jobs more often than women, non-fatal injury risk explains 4 to 5 percent of the gender gap in employer--occupation pay, or roughly 1 to 2 percent of the overall weekly wage gap.
Yet men and women sort far more sharply across collective agreements and industries than across safer and riskier cells, and a large share of the gender difference in accidents happens within the same firm and broad occupation.

Because employers price injury risk proportionally to wages, women's lower baseline earnings account for nearly all of their smaller annual euro premium; a smaller euro figure does not imply flatter risk pricing or a lower valuation of safety.
Likewise, because equilibrium wage slopes mix employer safety savings with partial compensation for worker harm, safety policy cannot be judged from wages alone: reducing workplace hazard can raise worker welfare even when compensating pay falls.

Our results point to three directions for future work.
Linking individual accident claims to detailed task assignments, narrower job titles, and collective-agreement pay grades would test whether the large gender injury gap inside broad cells carries compensating differentials that our cell-level measure misses.
Exogenous changes in safety inspections, workplace mandates, or experience-rated insurance would separate employer abatement costs from workers' willingness to pay for safety, which is needed to measure the net welfare effects of safety regulation.
Finally, looking beyond acute physical accidents to chronic occupational health risks would show how broader health hazards compare with amenities such as schedule flexibility.

\FloatBarrier
\renewcommand{\bibfont}{\small\singlespacing}
\AtEndEnvironment{thebibliography}{\clearpage}
\bibliography{paper}

\clearpage

\appendix

\section{Additional tables}\label{app:tables}

\begin{table}[htbp]
\caption{Employer--occupation pay regressions, industry fixed effects}
\begin{tabular*}{\textwidth}{@{\extracolsep{\fill}}p{4.5cm}cccc@{}}
\toprule
& \multicolumn{2}{c}{\textbf{OLS}} & \multicolumn{2}{c}{\textbf{2SLS}} \\
\cmidrule(lr){2-3} \cmidrule(lr){4-5}
& Men & Women & Men & Women \\
& (1) & (2) & (3) & (4) \\
\midrule
\multicolumn{5}{@{}l}{\textit{A. Slopes by gender}} \\
Productivity, \(\gamma_g\) & 0.1284 & 0.1170 & 0.1267 & 0.1146 \\
& (0.0052) & (0.0060) & (0.0052) & (0.0061) \\
Injury risk, \(\delta_g\) & 0.7382 & 0.5950 & 1.0258 & 0.8519 \\
& (0.1032) & (0.1447) & (0.1504) & (0.1989) \\
First-stage \(F\) & --- & --- & 580.0 & 580.0 \\
\midrule
\multicolumn{5}{@{}l}{\textit{B. Gender differences and ratios}} \\
\(\gamma_M-\gamma_F\), direct & \multicolumn{2}{c}{0.0114} & \multicolumn{2}{c}{0.0121} \\
& \multicolumn{2}{c}{(0.0034)} & \multicolumn{2}{c}{(0.0034)} \\
\(\delta_M-\delta_F\), direct & \multicolumn{2}{c}{0.1432} & \multicolumn{2}{c}{0.1739} \\
& \multicolumn{2}{c}{(0.1055)} & \multicolumn{2}{c}{(0.1475)} \\
\addlinespace[.2cm]
\(\gamma_F/\gamma_M\) & \multicolumn{2}{c}{0.911} & \multicolumn{2}{c}{0.905} \\
\(\delta_F/\delta_M\) & \multicolumn{2}{c}{0.806} & \multicolumn{2}{c}{0.830} \\
\addlinespace[.2cm]
Observations & \multicolumn{2}{c}{45,850} & \multicolumn{2}{c}{45,850} \\
\bottomrule
\end{tabular*}

\par
\note[Note]{
The table reports the cell-level regressions from Panels A and B of Table~\ref{tab:fo_slopes} with two-digit NACE Rev.~2 industry fixed effects in place of collective-agreement (CCNL) fixed effects.
The estimation sample is identical to Table~\ref{tab:fo_slopes} (45,850 dual-gender cells in the dual-connected sample); regressions are weighted by pooled cell person-years.
In columns 3 and 4, the injury effect is instrumented with its split-sample counterpart via symmetric stacked 2SLS.
The ``direct'' rows in Panel B estimate the same slopes on the within-cell pay gap $\hat\rho_{fo}^M - \hat\rho_{fo}^F$ so that standard errors account for the covariance between male and female cell effects.
The gender ratios are point estimates.
These estimates enter the decomposition in Table~\ref{tab:deco_industry}.
Standard errors clustered at the employer level are in parentheses.}
\label{tab:coefficients_industry}
\end{table}

\begin{table}[htbp]
\caption{Decomposition of the gender gap in employer--occupation pay, industry fixed effects}
\begin{tabular*}{\textwidth}{@{\extracolsep{\fill}}p{6.7cm}cccc@{}}
\toprule
& \multicolumn{2}{c}{\textbf{OLS}} & \multicolumn{2}{c}{\textbf{2SLS}} \\
\cmidrule(lr){2-3} \cmidrule(lr){4-5}
& Level & \textit{Share} & Level & \textit{Share} \\
& (1) & (2) & (3) & (4) \\
\midrule
\multicolumn{5}{@{}l}{\textit{A. Pay schedule}} \\
\quad Occupation + industry (combined) & 0.0158 & \textit{20.3} & 0.0149 & \textit{19.1} \\
\quad Productivity & 0.0120 & \textit{15.3} & 0.0127 & \textit{16.3} \\
\quad Injury risk & 0.0011 & \textit{1.4} & 0.0013 & \textit{1.6} \\
\quad Remainder & $-$0.0011 & \textit{$-$1.4} & $-$0.0011 & \textit{$-$1.4} \\
\textbf{Pay schedule} & \textbf{0.0278} & \textbf{\textit{35.6}} & \textbf{0.0278} & \textbf{\textit{35.6}} \\
\midrule
\multicolumn{5}{@{}l}{\textit{B. Allocation}} \\
\quad Occupation & $-$0.0122 & \textit{$-$15.6} & $-$0.0124 & \textit{$-$15.9} \\
\quad Industry & 0.0250 & \textit{32.0} & 0.0250 & \textit{32.1} \\
\quad Productivity & 0.0313 & \textit{40.2} & 0.0307 & \textit{39.4} \\
\qquad industry & 0.0251 & \textit{32.2} & 0.0246 & \textit{31.5} \\
\qquad employer within industry & 0.0062 & \textit{8.0} & 0.0061 & \textit{7.8} \\
\quad Injury risk & 0.0018 & \textit{2.4} & 0.0026 & \textit{3.4} \\
\qquad industry & 0.0010 & \textit{1.2} & 0.0014 & \textit{1.8} \\
\qquad occupation within industry & 0.0005 & \textit{0.6} & 0.0007 & \textit{0.9} \\
\qquad employer within industry--occupation & 0.0004 & \textit{0.5} & 0.0006 & \textit{0.7} \\
\quad Remainder & 0.0043 & \textit{5.5} & 0.0043 & \textit{5.5} \\
\textbf{Allocation} & \textbf{0.0502} & \textbf{\textit{64.4}} & \textbf{0.0502} & \textbf{\textit{64.4}} \\
\midrule
\textbf{Gap on \(\mathcal{C}\)} & \textbf{0.0780} & \textbf{\textit{100.0}} & \textbf{0.0780} & \textbf{\textit{100.0}} \\
\addlinespace[.3cm]
Sorting across industries, total & 0.0510 & \textit{65.4} & 0.0510 & \textit{65.4} \\
\bottomrule
\end{tabular*}

\par
\note[Note]{
The table reports the Kitagawa--Oaxaca--Blinder decomposition of equation~\eqref{eq:KOB_full} across the 45,850 dual-gender cells $\mathcal C$, with two-digit NACE Rev.~2 industries as the pay-setting unit.
``Level'' is in log units (multiply by 100 for log points); ``Share'' is the percentage of the 7.80 log-point gender gap in employer--occupation pay on $\mathcal C$.
In the pay-schedule block, occupation and industry fixed effects appear as one combined row because only their sum is identified.
In the allocation block, productivity is split into sorting between industries and across employers within an industry, and injury risk into sorting between industries, between occupations within an industry, and across employers within an industry and occupation.
The bottom row, ``Sorting across industries, total,'' equals $\mathcal A_{\mathrm{unit}}$ in equation~\eqref{eq:unit_total}: the industry row plus the between-industry productivity and injury rows.
Columns 3 and 4 use the symmetric split-sample 2SLS slopes from Table~\ref{tab:coefficients_industry}. Shares may not sum exactly due to rounding.}
\label{tab:deco_industry}
\end{table}

\begin{table}[htbp]
\caption{Employer--occupation pay regressions, net sales per worker}
\begin{tabular*}{\textwidth}{@{\extracolsep{\fill}}p{4.5cm}cccc@{}}
\toprule
& \multicolumn{2}{c}{\textbf{OLS}} & \multicolumn{2}{c}{\textbf{2SLS}} \\
\cmidrule(lr){2-3} \cmidrule(lr){4-5}
& Men & Women & Men & Women \\
& (1) & (2) & (3) & (4) \\
\midrule
\multicolumn{5}{@{}l}{\textit{A. Contract fixed effects}} \\
Productivity, \(\gamma_g\) & 0.0646 & 0.0572 & 0.0628 & 0.0556 \\
& (0.0039) & (0.0043) & (0.0039) & (0.0044) \\
Injury risk, \(\delta_g\) & 0.7092 & 0.6589 & 0.9823 & 0.9275 \\
& (0.1260) & (0.1766) & (0.1910) & (0.2311) \\
First-stage \(F\) & --- & --- & 205.9 & 205.9 \\
\addlinespace[.2cm]
\(\gamma_M-\gamma_F\), direct & \multicolumn{2}{c}{0.0074} & \multicolumn{2}{c}{0.0073} \\
& \multicolumn{2}{c}{(0.0019)} & \multicolumn{2}{c}{(0.0019)} \\
\(\delta_M-\delta_F\), direct & \multicolumn{2}{c}{0.0503} & \multicolumn{2}{c}{0.0548} \\
& \multicolumn{2}{c}{(0.1443)} & \multicolumn{2}{c}{(0.1912)} \\
\addlinespace[.2cm]
\(\gamma_F/\gamma_M\) & \multicolumn{2}{c}{0.886} & \multicolumn{2}{c}{0.884} \\
\(\delta_F/\delta_M\) & \multicolumn{2}{c}{0.929} & \multicolumn{2}{c}{0.944} \\
\addlinespace[.2cm]
Observations & \multicolumn{2}{c}{45,850} & \multicolumn{2}{c}{45,850} \\
\midrule
\multicolumn{5}{@{}l}{\textit{B. Industry fixed effects}} \\
Productivity, \(\gamma_g\) & 0.0699 & 0.0625 & 0.0688 & 0.0612 \\
& (0.0041) & (0.0045) & (0.0040) & (0.0045) \\
Injury risk, \(\delta_g\) & 0.7506 & 0.6076 & 1.0532 & 0.8784 \\
& (0.1147) & (0.1499) & (0.1658) & (0.2054) \\
First-stage \(F\) & --- & --- & 578.6 & 578.6 \\
\addlinespace[.2cm]
\(\gamma_M-\gamma_F\), direct & \multicolumn{2}{c}{0.0074} & \multicolumn{2}{c}{0.0076} \\
& \multicolumn{2}{c}{(0.0021)} & \multicolumn{2}{c}{(0.0021)} \\
\(\delta_M-\delta_F\), direct & \multicolumn{2}{c}{0.1431} & \multicolumn{2}{c}{0.1748} \\
& \multicolumn{2}{c}{(0.1059)} & \multicolumn{2}{c}{(0.1481)} \\
\addlinespace[.2cm]
\(\gamma_F/\gamma_M\) & \multicolumn{2}{c}{0.894} & \multicolumn{2}{c}{0.889} \\
\(\delta_F/\delta_M\) & \multicolumn{2}{c}{0.809} & \multicolumn{2}{c}{0.834} \\
\addlinespace[.2cm]
Observations & \multicolumn{2}{c}{45,850} & \multicolumn{2}{c}{45,850} \\
\bottomrule
\end{tabular*}

\par
\note[Note]{
The table repeats the cell-level regressions from Panels A and B of Table~\ref{tab:fo_slopes} (contract fixed effects) and Table~\ref{tab:coefficients_industry} (industry fixed effects), replacing excess log value added per worker with excess log net sales per worker.
Excess log net sales per worker is firm-year log net sales per worker minus the hospitality mean (NACE divisions 55--56), truncated below at zero and averaged over each firm's observed years.
Panel A includes occupation and collective-agreement (CCNL) fixed effects; Panel B includes occupation and two-digit NACE Rev.~2 industry fixed effects.
In columns 3 and 4, the injury effect is instrumented with its split-sample counterpart via symmetric stacked 2SLS.
The ``direct'' rows estimate the same slopes on the within-cell pay gap $\hat\rho_{fo}^M - \hat\rho_{fo}^F$.
The gender ratios are point estimates.
The estimation sample is identical to Tables~\ref{tab:fo_slopes} and~\ref{tab:coefficients_industry} (45,850 dual-gender cells).
Standard errors clustered at the employer level are in parentheses.}
\label{tab:regressions_coefs_firm_level_sales}
\end{table}

\clearpage

\section{Additional figures}\label{app:figures}

\begin{figure}[htbp]
\caption{Distribution of injuries across sectors in INAIL data}
\label{fig:distr_by_sector_inail}
\includegraphics[scale=0.9]{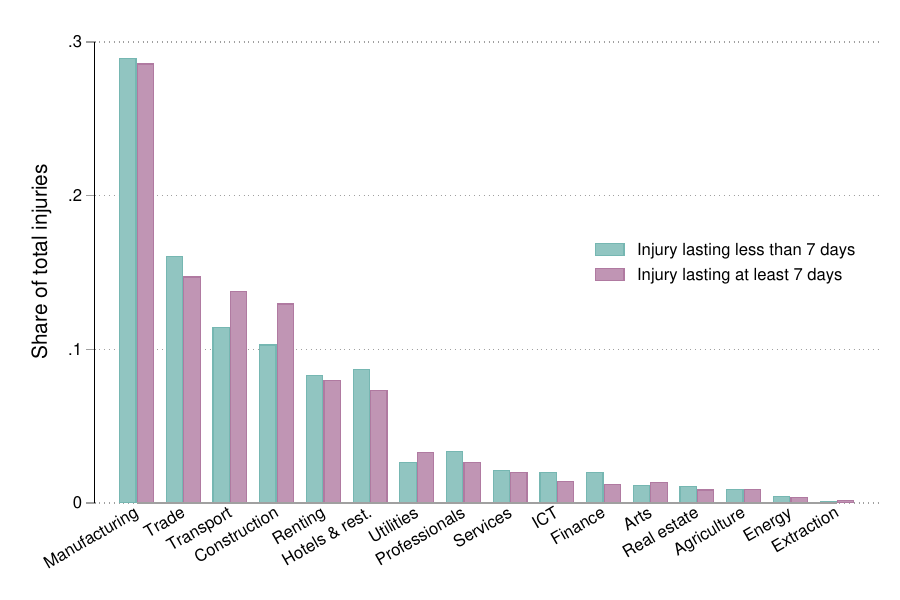}
\note[Note]{
The figure shows the distribution of workplace injuries recorded in publicly available INAIL statistics over 2014--2018, by NACE Rev.~2 section and absence duration.
For each sector, one bar reports the share of injuries lasting fewer than seven days and the other reports the share lasting seven days or more.
Injuries lasting at least seven days correspond to those recorded in INPS archives and analyzed in this paper.}
\end{figure}

\begin{figure}[htbp]
\caption{Annual workplace injuries and injury rates over time, by gender}
\label{fig:injuries_over_time_gender_pct}
\includegraphics[scale=0.85]{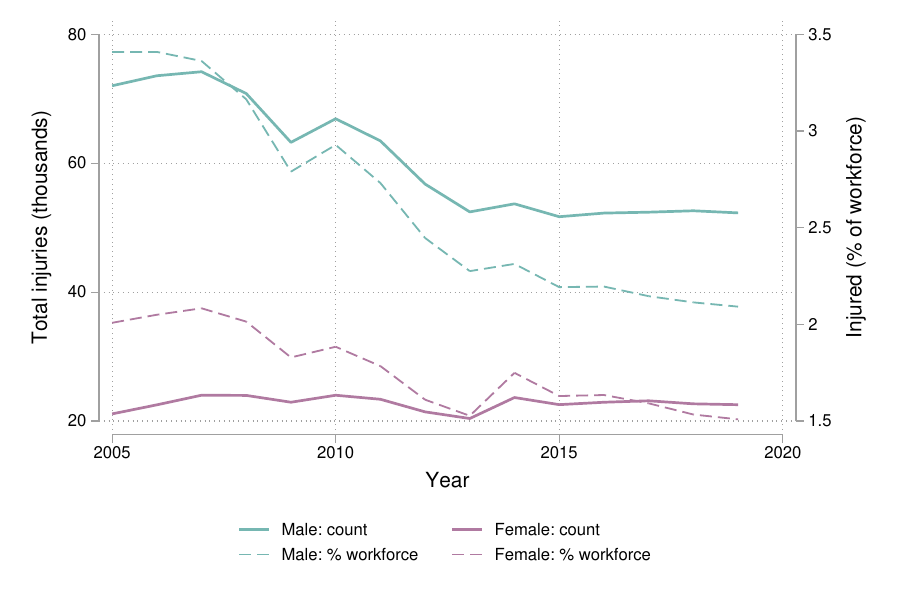}
\note[Note]{
The figure reports total annual injuries (in thousands, left axis) and the annual injury rate (percentage of the workforce injured, right axis), separately by gender in the BdI sample over 2005--2019.}
\end{figure}

\begin{figure}[htbp]
\caption{Share of workers with multiple workplace injuries, by gender}
\label{fig:repeat_injury_gender_panel}
\includegraphics[scale=0.85]{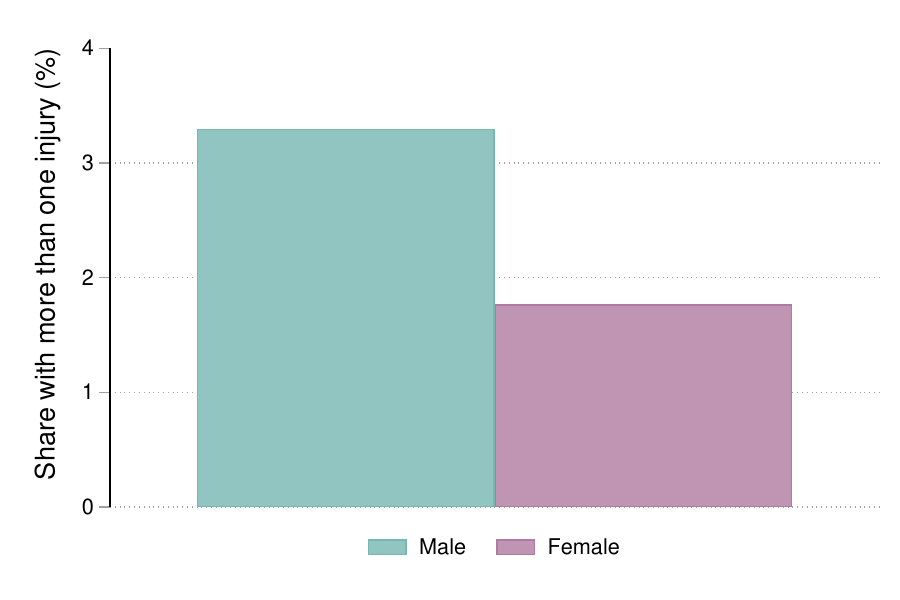}
\note[Note]{
The figure reports the share of workers in the BdI sample who experience more than one recorded workplace injury over 2005--2019, by gender.}
\end{figure}

\begin{figure}[p]
\caption{Injury rate by contract and work schedule, by gender}
\label{fig:panel_injury_perm_parttime}

\subcaptionbox{By contract\label{fig:perm_gender_rate_panel}}{%
  \includegraphics[scale=0.45]{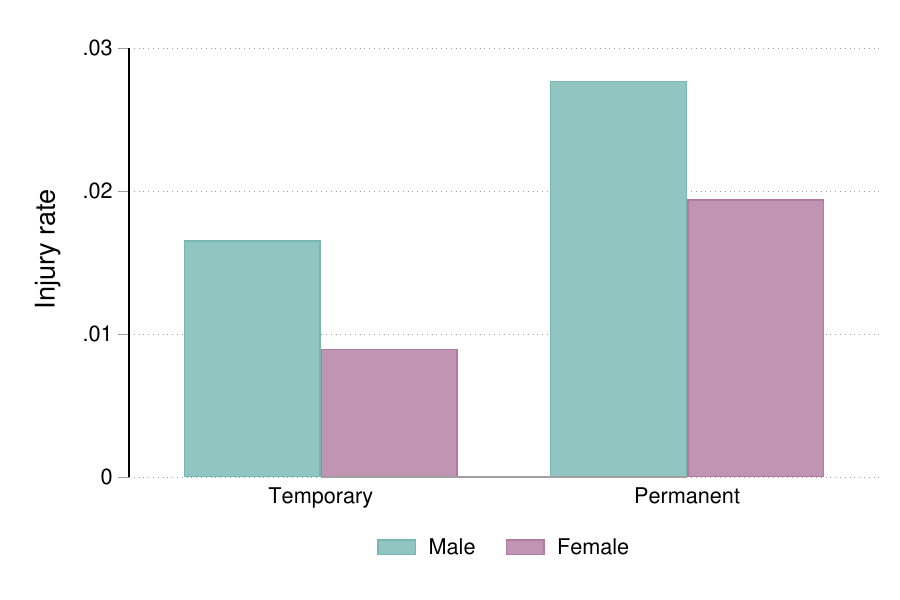}}%
\hfill
\subcaptionbox{By work schedule\label{fig:parttime_gender_rate_panel}}{%
  \includegraphics[scale=0.45]{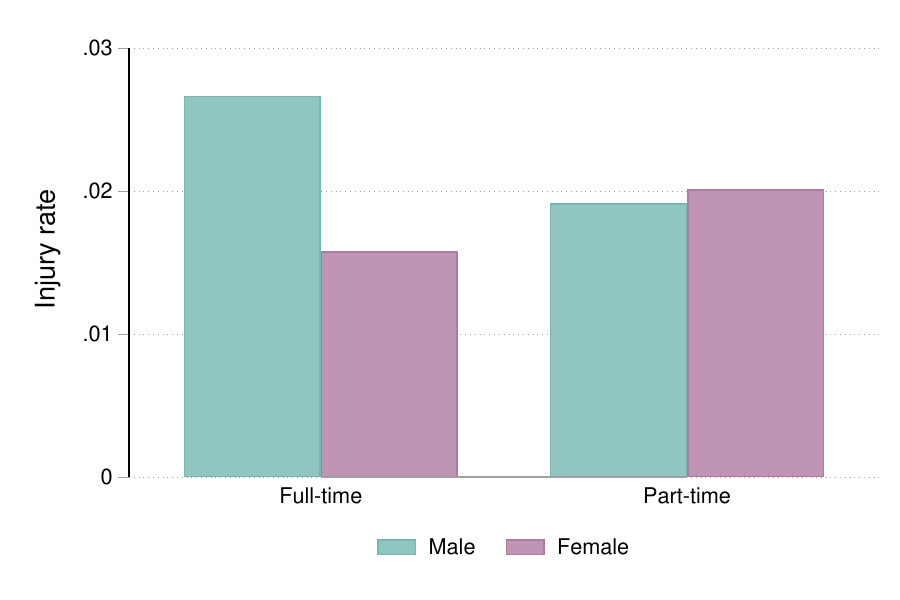}}\\[1em]

\note[Note]{
The figure reports average annual injury rates by contract type (temporary versus permanent, Panel A) and work schedule (full-time versus part-time, Panel B) for men and women in the BdI sample (2005--2019).}
\end{figure}

\begin{figure}[p]
\caption{Injury rate by detailed industry, by gender}
\label{fig:industry_rate}
\includegraphics[scale=0.60]{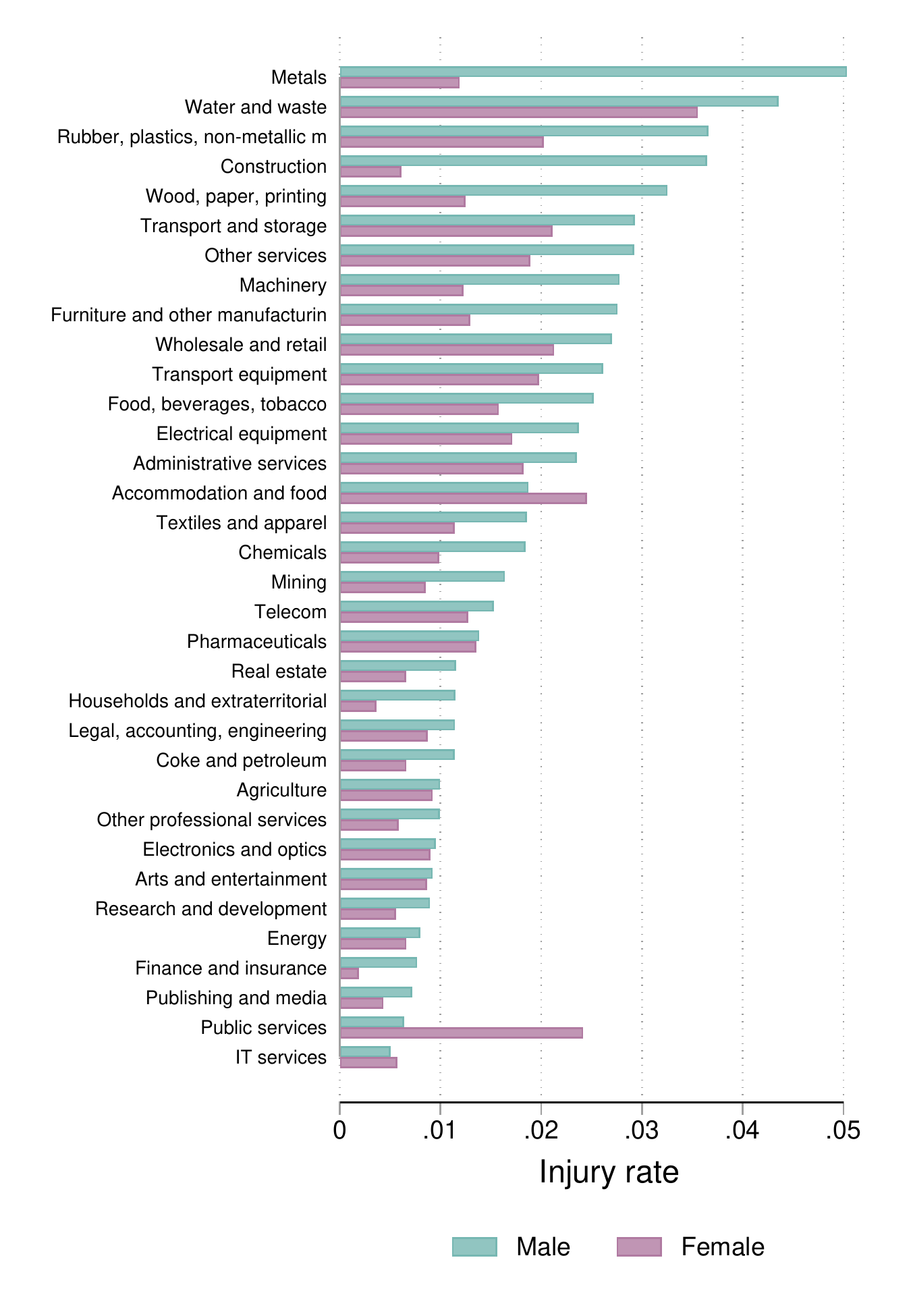}
\note[Note]{
The figure reports average annual injury rates across 34 detailed NACE Rev.~2 industries for men and women in the BdI sample (2005--2019), ordered by the male injury rate.}
\end{figure}

\begin{figure}[htbp]
\caption{Distribution of injury counts across firms with recorded accidents}
\label{fig:firm_injury_dist}
\includegraphics[scale=0.9]{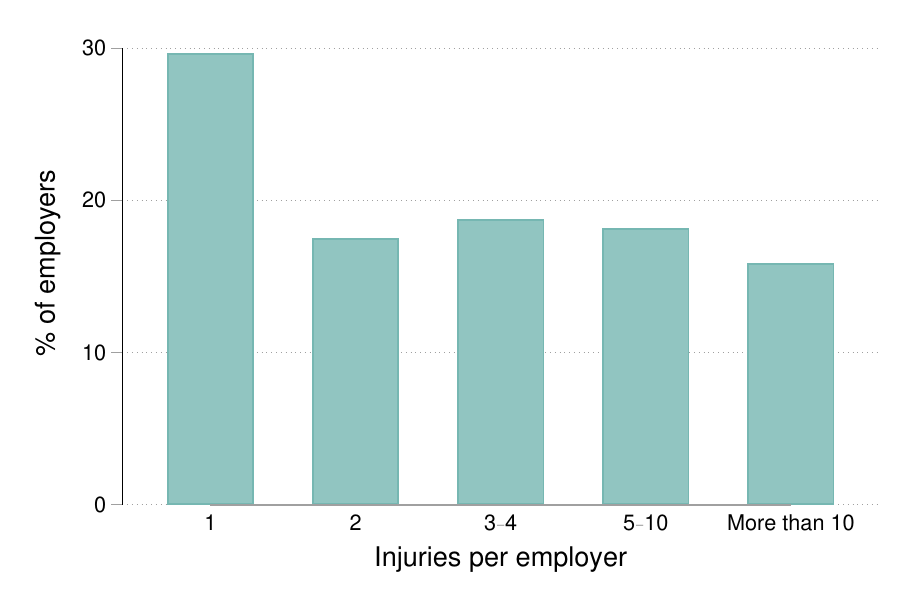}
\note[Note]{
The figure reports the distribution of total recorded workplace injuries over 2005--2019 among firms in the BdI sample with at least one injury.}
\end{figure}

\begin{figure}[p]
\caption{Exogenous mobility tests for workplace injuries}
\label{fig:mobility}

\subcaptionbox{Mobility event study\label{fig:eventstudy}}{%
  \includegraphics[scale=0.49]{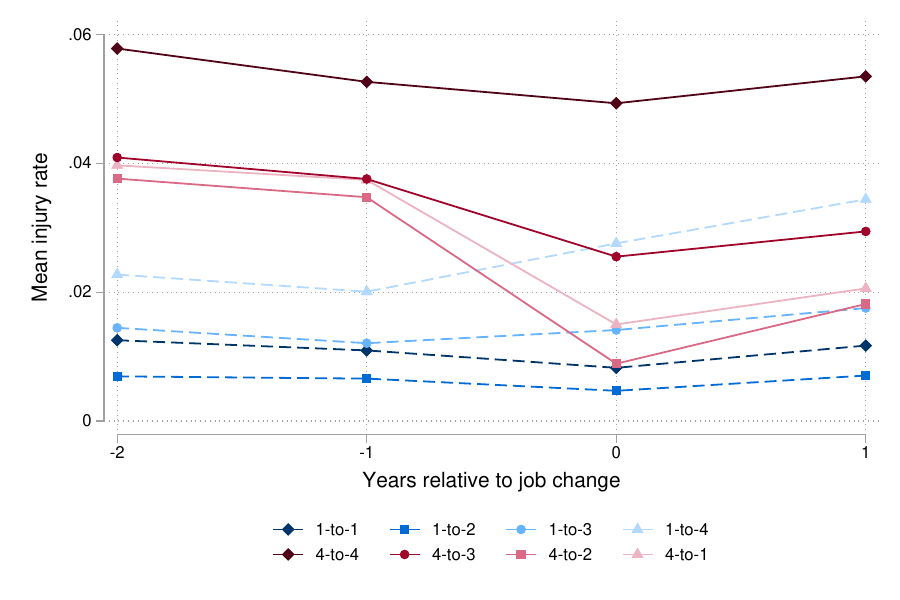}}%
\hfill
\subcaptionbox{Mobility event study (same quartile)\label{fig:eventstudy_same}}{%
  \includegraphics[scale=0.49]{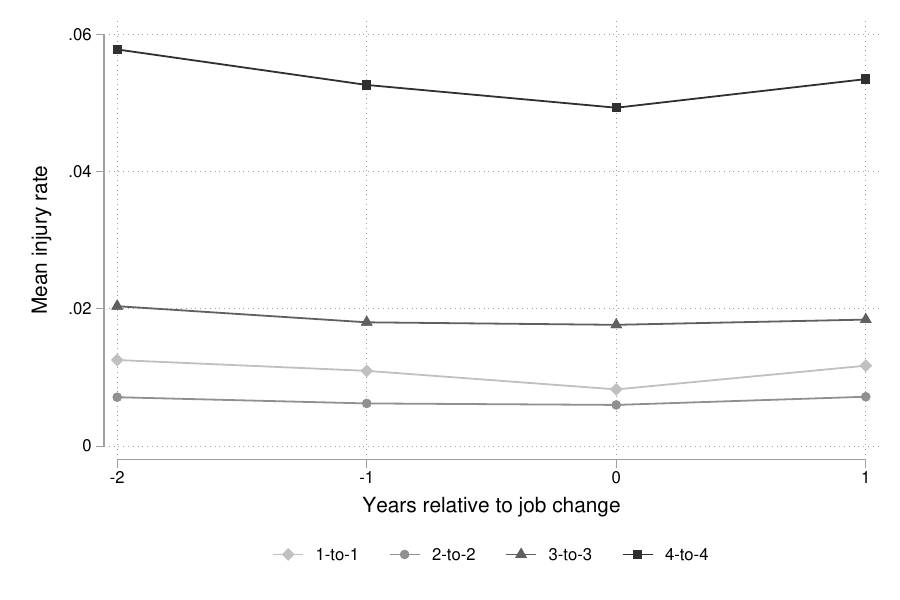}}%

\subcaptionbox{Symmetry test\label{fig:simmetry}}{%
  \includegraphics[scale=0.49]{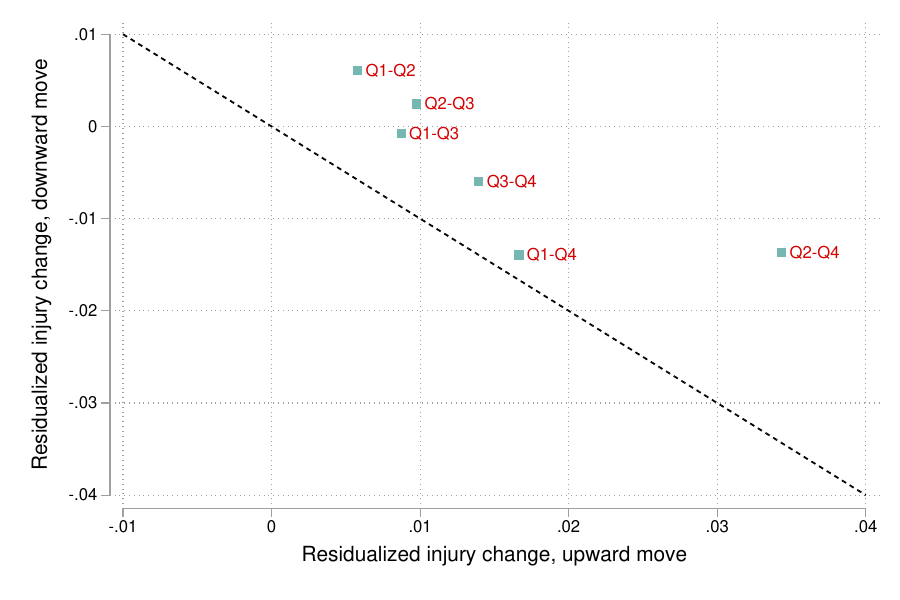}}%
\hfill
\subcaptionbox{Symmetry test (net of same-quartile moves)\label{fig:simmetry_c}}{%
  \includegraphics[scale=0.49]{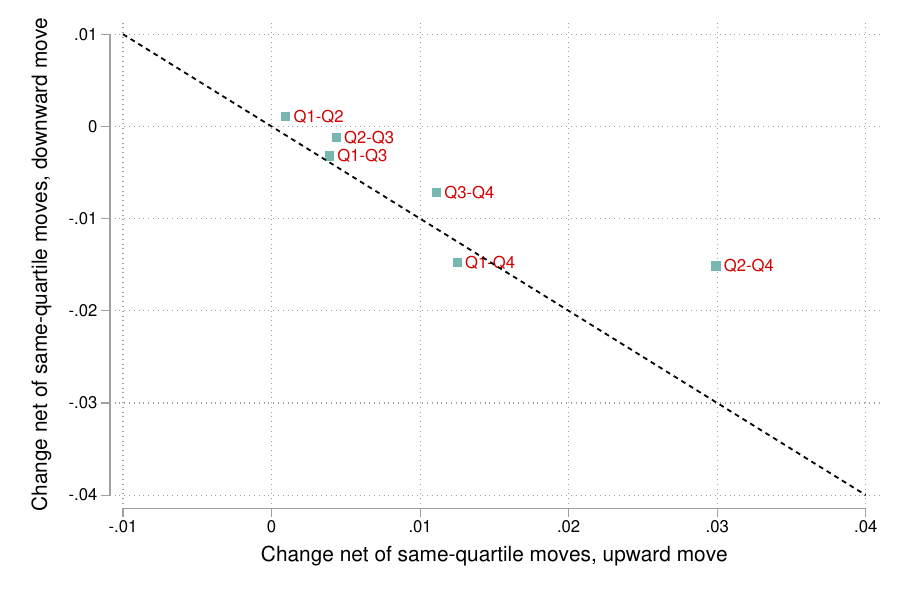}}%

\note[Note]{
The figure reports exogenous mobility tests for the AKM injury model in the full INPS sample (2005--2019).
Employers are grouped into annual quartiles of leave-out coworker injury rates, and isolated employer changes are tracked from two years before ($t=-2$) to one year after ($t=1$) the move.
Panel A plots average injury probabilities for workers moving out of first-quartile firms and fourth-quartile firms to each destination quartile.
Panel B plots the corresponding profiles for moves within the same quartile.
Panels C and D plot injury changes for opposite moves between quartile pairs ($q \to q'$ against $q' \to q$): Panel C uses injury probabilities residualized on a quadratic in age, occupation-by-tenure dummies, and year fixed effects, and Panel D plots raw changes net of same-quartile moves.}
\end{figure}

\begin{figure}[p]
\centering
\caption{Mean AKM injury residuals by firm and worker effect deciles}
\label{fig:residuals_distr}
\includegraphics[width=0.92\linewidth,height=0.38\textheight,keepaspectratio]{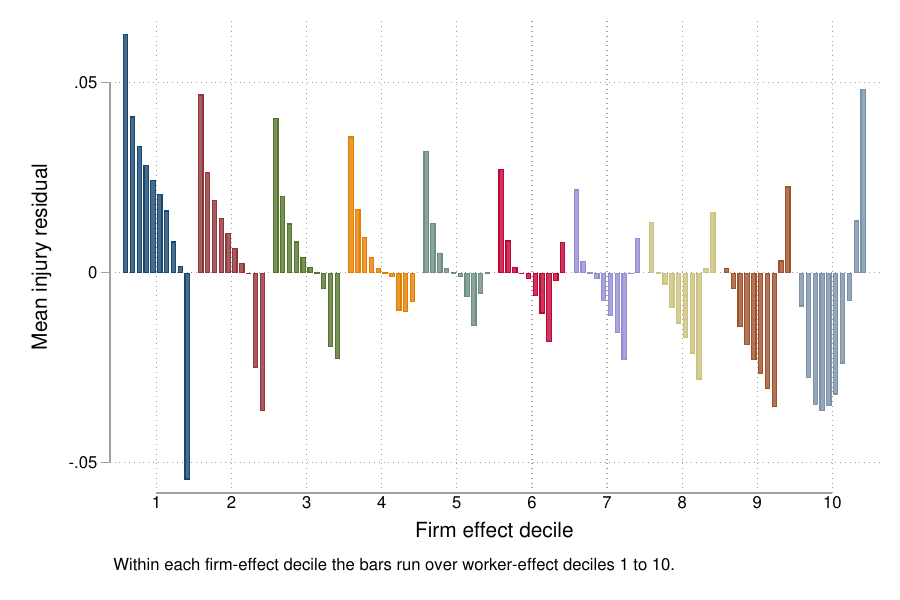}
\note[Note]{
The figure reports mean residuals from the pooled employer-level AKM injury model on the full INPS sample across deciles of worker and firm injury effects.
The 100 bars display the ten worker-effect deciles within each firm-effect decile, colored by firm-effect decile and labeled at the center of each group.}
\end{figure}

\begin{figure}[p]
\centering
\caption{Joint distribution of firm and worker AKM injury effect deciles}
\label{fig:joint_distr}
\includegraphics[width=0.92\linewidth,height=0.38\textheight,keepaspectratio]{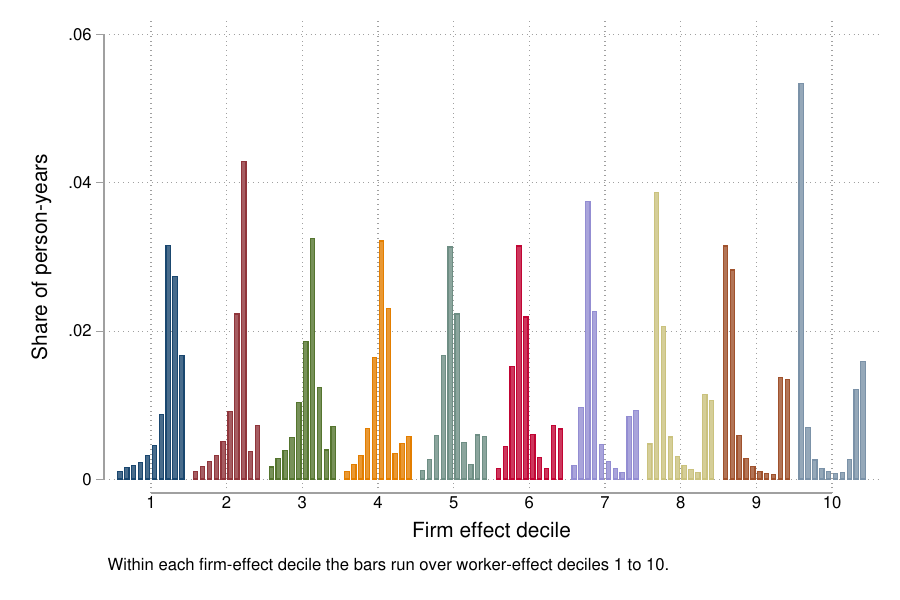}
\note[Note]{
The figure reports the share of person-years in each pair of worker- and firm-effect deciles from the pooled employer-level AKM injury model on the full INPS sample.
The 100 bars display the ten worker-effect deciles within each firm-effect decile, colored by firm-effect decile and labeled at the center of each group.}
\end{figure}

\begin{figure}[p]
\caption{Employer--occupation wage effects, productivity, and injury risk}
\label{fig:FE_corr}

\subcaptionbox{Productivity, contract fixed effects\label{fig:wageffe_nlvapw}}{%
  \includegraphics[scale=0.45]{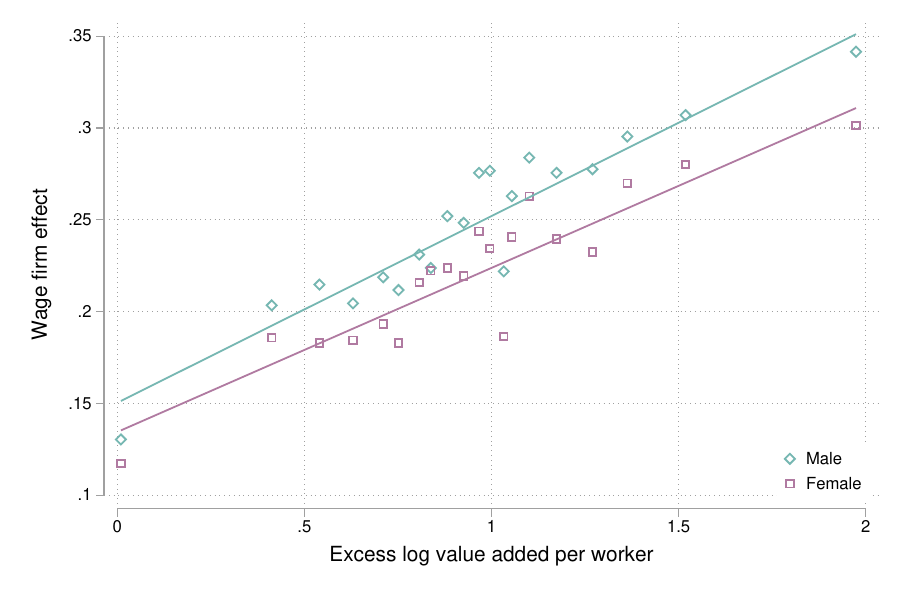}}%
\hfill
\subcaptionbox{Injury risk, contract fixed effects\label{fig:wageffe_injffe}}{%
  \includegraphics[scale=0.45]{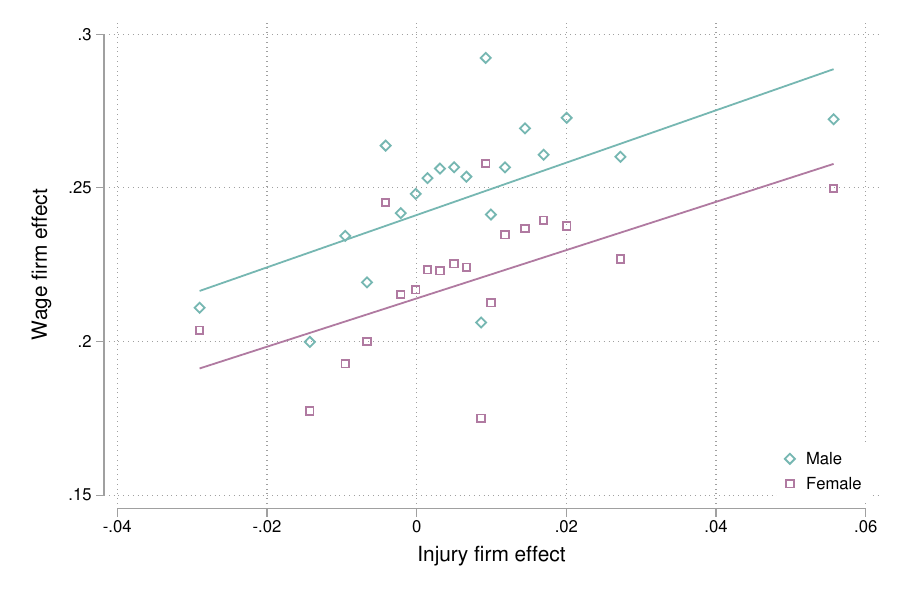}}%

\subcaptionbox{Productivity, industry fixed effects\label{fig:wageffe_nlvapw_industry}}{%
  \includegraphics[scale=0.45]{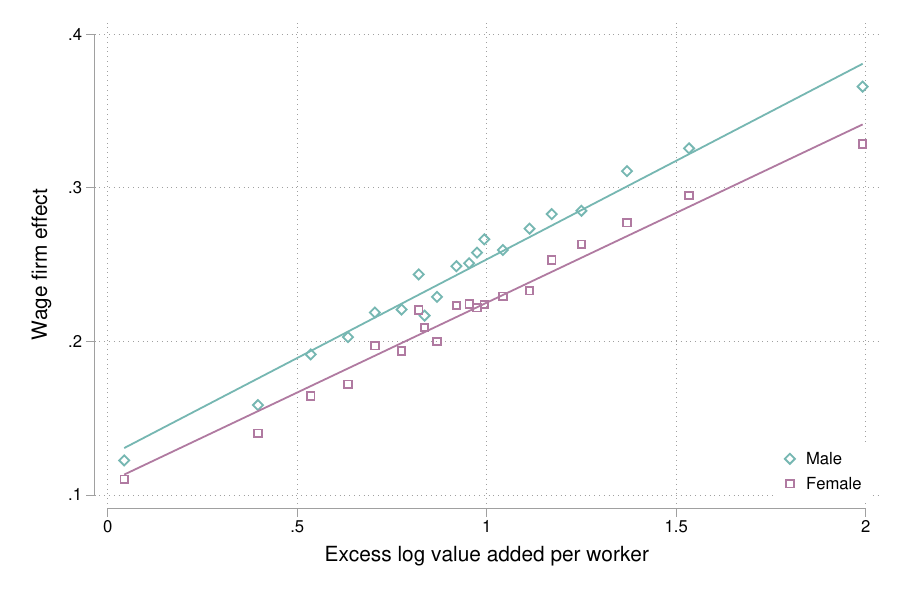}}%
\hfill
\subcaptionbox{Injury risk, industry fixed effects\label{fig:wageffe_injffe_industry}}{%
  \includegraphics[scale=0.45]{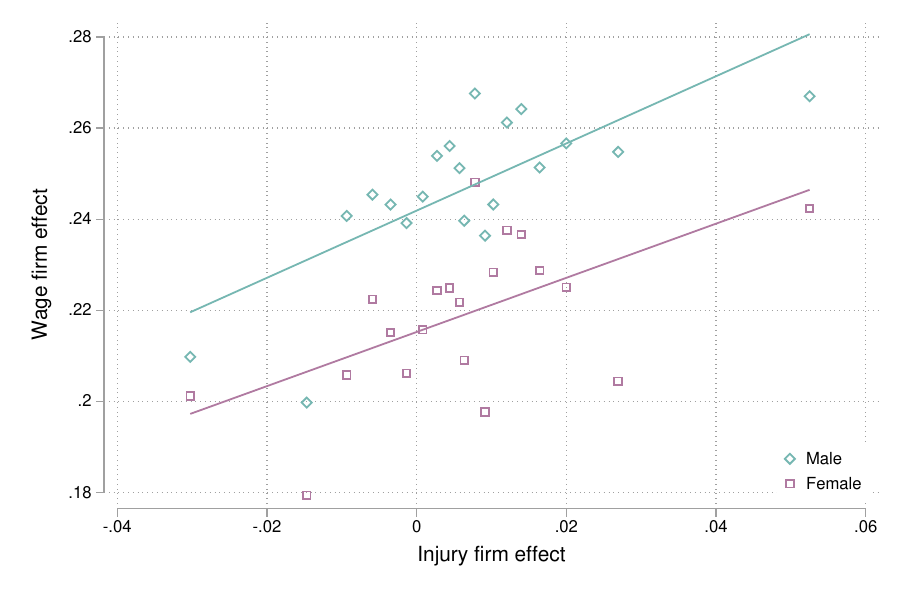}}%

\note[Note]{
The figure reports binned scatter plots of gender-specific employer--occupation wage effects against excess log value added per worker and pooled employer--occupation injury effects.
Panels A and B include collective-agreement (CCNL) fixed effects; Panels C and D include two-digit NACE Rev.~2 industry fixed effects.
All panels also control for broad occupation and the other employer characteristic.
Each panel uses the 45,850 dual-gender cells, controls, and pooled person-year weights of the corresponding OLS regressions in Table~\ref{tab:fo_slopes} (Panels A and B of this figure) and Table~\ref{tab:coefficients_industry} (Panels C and D), so the fitted lines match the baseline OLS slopes reported in those tables.}
\end{figure}

\clearpage

\section{Proofs}\label{app:proofs}

\begin{proof}[Proof of Proposition~\ref{prop:log_akm}]
Under Assumption~\ref{ass:neutral_efficiency}, for any match with positive surplus ($S_{fj}^g>0$), maximizing the generalized Nash product $\bigl(W_{ifj}^g - A_i[B_g+V_g(h_{fj})]\bigr)^{\beta_g}\bigl(A_i[Y(z_f)+y_j-C(h_{fj})] - W_{ifj}^g\bigr)^{1-\beta_g}$ with respect to $W_{ifj}^g$ gives the first-order condition
\[
\frac{\beta_g}{W_{ifj}^g - A_i\bigl[B_g+V_g(h_{fj})\bigr]}
=\frac{1-\beta_g}{A_i\bigl[Y(z_f)+y_j-C(h_{fj})\bigr] - W_{ifj}^g}.
\]
Solving for $W_{ifj}^g$ yields $W_{ifj}^g = A_i R_{fj}^g$, where $R_{fj}^g$ is given by~\eqref{eq:job_wage_index}.
Because $A_i>0$ and $R_{fj}^g>0$, taking logarithms yields $\log W_{ifj}^g = \log A_i + \log R_{fj}^g \equiv \alpha_i + \rho_{fj}^g$.
Differentiating $\rho_{fj}^g = \log R_{fj}^g$ via the second equality in~\eqref{eq:job_wage_index} gives $\partial\rho_{fj}^g/\partial x = (1/R_{fj}^g)\,\partial R_{fj}^g/\partial x$ for $x\in\{z_f, y_j, h_{fj}\}$, which produces~\eqref{eq:log_slope}.
All three derivatives are strictly positive because $\beta_g\in(0,1)$, $R_{fj}^g>0$, $Y'(z_f)>0$, $C'(h_{fj})<0$, and $V_g'(h_{fj})>0$.
\end{proof}

\begin{proof}[Proof of Proposition~\ref{prop:endogenous_sorting}]
For part~(i), the first equality in~\eqref{eq:job_wage_index} gives $R_{fj}^g - V_g(h_{fj}) = B_g + \beta_g S_{fj}^g$ for every bundle $(f,j)$.
Taking the difference between bundles $r$ and $s$ eliminates $B_g$ and yields $(R_r^g - R_s^g) - [V_g(h_r) - V_g(h_s)] = \beta_g(S_r^g - S_s^g)$.
For part~(ii), utility in bundle $(f,j)$ is $\mathcal U_{ifj}^g = B_g + \beta_g S_{fj}^g + a_{ifj}^g$, so conditional on choosing between $r$ and $s$, the worker weakly prefers $r$ if and only if $\mathcal U_{ir}^g - \mathcal U_{is}^g = \beta_g(S_r^g - S_s^g) + (a_{ir}^g - a_{is}^g) \ge 0$, or equivalently $a_{ir}^g - a_{is}^g \ge -\beta_g(S_r^g - S_s^g)$.
Evaluating the probability of this event under the continuous distribution $F_g$ of $a_{ir}^g - a_{is}^g$ gives $P_g(r\mid r,s\text{ available}) = \Pr\bigl(a_{ir}^g - a_{is}^g \ge -\beta_g(S_r^g - S_s^g)\bigr) = 1 - F_g\bigl(-\beta_g(S_r^g - S_s^g)\bigr)$, since continuity implies $\Pr\bigl(a_{ir}^g - a_{is}^g = -\beta_g(S_r^g - S_s^g)\bigr) = 0$.
\end{proof}

\end{document}